\pdfoutput=1
\documentclass[preprint,nopreprintline,11pt,a4paper]{elsarticle}
\usepackage[margin=25mm]{geometry}
\newcommand{\tightpar}{\looseness=-1\relax}
\usepackage[utf8]{inputenc}
\usepackage[T1]{fontenc}
\usepackage{amsmath,amssymb}
\usepackage{graphicx}
\usepackage{booktabs}
\usepackage{multirow}
\usepackage{xcolor}
\biboptions{numbers,sort&compress}
\usepackage[hidelinks]{hyperref}
\usepackage{url}

\hypersetup{pdftitle={Collisional-radiative rate coefficients of molecular hydrogen and its isotopologues for edge-plasma modelling},pdfauthor={Seiki Saito}}

\newcommand{\cms}{cm$^3$\,s$^{-1}$}
\newcommand{\mts}{m$^3$\,s$^{-1}$}

\begin{document}
\begin{frontmatter}
\title{Collisional--radiative rate coefficients of molecular hydrogen and its isotopologues for edge-plasma modelling}
\author{Seiki Saito\texorpdfstring{\corref{cor1}}{}}
\cortext[cor1]{Corresponding author. ORCID: \href{https://orcid.org/0000-0002-0332-8189}{0000-0002-0332-8189}}
\ead{saitos@yz.yamagata-u.ac.jp}
\affiliation{organization={Graduate School of Science and Engineering, Yamagata University},
            city={Yonezawa},
            country={Japan}}

\begin{abstract}
For models of the edge plasma of magnetic-confinement fusion reactors, we provide collisional--radiative rate coefficients for the destruction of H$_2$ in its vibrational and rotational levels $(v,J)$ and of HD, D$_2$, HT, DT and T$_2$ in their vibrational levels ($J=0$), split into fourteen channels by the final atoms, and the code that computes them. The tables of H$_2$, D$_2$ and T$_2$ ($J=0$) come with the uncertainty that follows from that of the atomic and molecular data used. The data of the molecular ion, including dissociative recombination (DR) resolved in the principal quantum number $n$ of the excited atom formed, come from a companion calculation. Molecule-activated recombination (MAR) proceeds mostly through charge exchange of vibrationally excited molecules, for which two calculations differ by up to a factor of two. With each input drawn from its estimated range, the 16--84\% range of MAR is 0.63--2.4 times the value of the tables for $v\le4$ at electron temperatures of 2.5--6.3~eV and electron densities of $10^{19}$--$10^{20}$~m$^{-3}$. MAR falls with density because the excited atoms formed by DR are ionized again; the shape of their $n$ distribution changes MAR by up to a factor of 2.0 at $10^{21}$~m$^{-3}$. The present data do not determine the isotope ratio of MAR: the 2.5--97.5\% range of the D$_2$/H$_2$ ratio of the ground level is 0.29--1.28 at 0.63--1.6~eV. The tables do not include the conversion of H$_2^+$ into H$_3^+$; corrections for it and for the ion temperature, the flow, the rotational and vibrational populations and the Lyman opacity are given separately.
\end{abstract}

\end{frontmatter}

\tableofcontents

\section{Introduction}\label{sec:intro}

\tightpar This paper is a data paper for models of the edge plasma of magnetic-confinement fusion reactors. It gives rate coefficients of fourteen destruction channels of H$_2(v,J)$, with $v$ and $J$ the vibrational and rotational quantum numbers of the molecule, and of its five isotopologues in their vibrational levels at $J=0$ (for D$_2$ there is also an approximate $(v,J)$ table), against the electron temperature $T_e$ and the electron density $n_e$. It gives the estimated input uncertainty, i.e.\ that of the atomic and molecular data (rate coefficients, cross sections and distributions) that enter the calculation, of molecule-activated recombination (MAR), of the net proton production and of the total destruction of H$_2$ ($J=0$, $T_e\le100$~eV) in two forms: as quantile factors, i.e.\ the factors on the table at given quantiles of the uncertainty, point by point (for D$_2$ and T$_2$ only for MAR), and as 200 coherent realizations, each a complete table computed from one draw of all inputs. It also gives corrections for the conditions that the tables do not contain, and the code with which the tables and the numbers of this paper were computed; the tables, their data and the code form the data record of this paper at Zenodo~\cite{ZenodoPaper2} (below, the record), and computing the main tables needs, besides the record, the data set of the companion paper and atomic and molecular data of third parties. The tables and the code will be made public with the journal article (Data availability). The molecular-ion data come from a companion paper~\cite{Paper1} (multichannel quantum-defect theory (MQDT): dissociative recombination (DR) resolved in the principal quantum number $n$ of the excited atom, dissociative excitation (DE) and rovibrational transitions of the six ions), the neutral molecule from molecular convergent close-coupling (MCCC)~\cite{Scarlett2021a,Scarlett2021,Scarlett2023,Scarlett2023b} and the atoms from R-matrix data~\cite{Anderson2000,Anderson2002}. The tables differ from those of the collisional--radiative (CR) codes Yacora~\cite{Wuenderlich2020,Bergmayr2026} and CRUMPET~\cite{Holm2021} and of the CR model of Sawada and Fujimoto~\cite{Sawada1995} in four respects: (i) the channels are complete paths classified by the final atoms, so that an edge-plasma code that follows the atoms does not count recombination twice; (ii) DR is resolved in the principal quantum number $n$ of the excited atom, so that the density dependence of MAR, which the effective coefficients of Sawada and Fujimoto also contain, is computed for every vibrational level from the fragment distribution of each ion state, conditional on that distribution, which the companion paper calls indicative and whose shape the uncertainty includes; (iii) the six isotopologues are treated with the levels and molecular-ion data of each molecule, with isotope-independent DR as the centre, and their ratios to H$_2$ are given with an uncertainty that keeps both signs of the open isotope dependences; (iv) the estimated uncertainty of every input is propagated into coherent realizations of the whole table of H$_2$ ($J=0$), which population averages and transport runs need.

\tightpar The edge plasma is the outer, cooler part of the plasma of the reactor; it flows along the magnetic field lines to the target plates of the divertor, the part of the reactor vessel that receives the exhausted heat and particles. In a detached divertor the plasma in front of these plates has become so cold that fewer ions reach them. There, a proton of the plasma is turned into an atom by charge exchange (CX) with a vibrationally excited molecule, and the molecular ion formed recombines with an electron; or an electron forms a negative ion by dissociative attachment (DA), and the negative ion recombines with a proton of the plasma. In both cases the net result is that the plasma loses one ion and one electron. This is MAR; it competes with electron--ion recombination (EIR) as a sink of the plasma~\cite{Krasheninnikov1997,Pigarov1996,Ohno1998,Kukushkin2017}, and in detached plasmas of the tokamaks TCV, MAST-U and JET much of the Balmer emission has been attributed to molecular processes~\cite{Verhaegh2021,Verhaegh2023MU,Karhunen2022}. Edge-plasma codes use effective rate coefficients of CR models~\cite{Sawada1995,SawadaGoto2016,AMJUEL,Holm2022,Chandra2023,Wuenderlich2020,Bergmayr2026}, with CX of excited molecules from trajectory-surface-hopping calculations~\cite{Ichihara2000,IchiharaAPID2001} or scaled ground-state data (H2VIBR~\cite{H2VIBR,Reiter2005}, like AMJUEL~\cite{AMJUEL} a data file of the neutral-particle transport code EIRENE, here for H$_2$ resolved in $v$) and the molecular-ion fits of Janev et al.~\cite{Janev2003}; in the edge-plasma code SOLPS-ITER the choice of the molecular CX changes the molecular-ion density and the molecular Balmer emission of detached plasmas~\cite{Verhaegh2023}.

\tightpar A fusion reactor burns deuterium and tritium, so that the molecules of its edge plasma are mainly D$_2$, DT and T$_2$, not H$_2$. The rate coefficients in the codes are nevertheless mostly those of H$_2$. EIRENE uses them for the heavier molecules because data for each isotope are often not available, and rescales only the reactions with ions, by the mass of the ion and with the same cross section for all isotopes. Verhaegh et al.\ found that this rescaling of the CX makes the D$_2^+$ density in simulations of a detached plasma more than 100 times smaller, and call for a revision of the molecular rate coefficients of edge-plasma codes~\cite{Verhaegh2023}. Holm et al.\ computed effective rate coefficients for D$_2$ with electron-impact cross sections of D$_2$ in its electronic ground state, but with data of H$_2$, in part rescaled, for the other reactions~\cite{Holm2023}. We know of no published set of rate coefficients of this kind that covers all six molecules. The present tables provide one, computed with the levels and the molecular-ion data of each molecule. Where the isotope dependence of a reaction is not known, as for CX, it is estimated and its uncertainty is given (section~\ref{sec:iso}).

\tightpar Sections~\ref{sec:model} and~\ref{sec:data} describe the model and the atomic and molecular data from which the tables are computed, section~\ref{sec:results} the results, section~\ref{sec:uncert} the uncertainties and the measurements that would reduce them, section~\ref{sec:example} the comparison with the data and treatments of edge codes and section~\ref{sec:use} the conditions of the tables and their corrections; the Explanation of Tables describes the tables and files of the record.

\section{Collisional--radiative model}\label{sec:model}

\tightpar A molecule H$_2(v,J)$ in the electronic ground state is destroyed by four entrance processes: dissociation by electron impact without ionization (DS; through the triplet or singlet states), ionization (ION; into H$_2^+(v')$, with $v'$ the vibrational level of the ion, or H(1s)+H$^+$), CX (into H$_2^+(v')$) and DA (into H$^-$). The molecular ion, in quasi-steady state over its rovibrational levels, is destroyed by DR ($\mathrm{H}_2^++\mathrm{e}\to\mathrm{H}+\mathrm{H}(n)$), DE ($\to\mathrm{H}+\mathrm{H}^++\mathrm{e}$) and dissociative ionization (DI); H$^-$ by mutual neutralization (MN) with protons and by detachment. Every excited atom H($n$), $n=2$--35, is followed in an atomic CR model (rates of Johnson~\cite{Johnson1972}, R-matrix data~\cite{Anderson2000,Anderson2002} for $n\le5$, statistically populated sublevels of the orbital quantum number $l$) to the ground state or to ionization; $n$ without a subscript is always the principal quantum number, and with a subscript a density. The excited atoms are treated as in the CR model of Sawada and Fujimoto~\cite{Sawada1995}, there for the atoms from the dissociative excitation of H$_2$, and in its later version~\cite{SawadaGoto2016}, also for those of MAR. Their populations are taken to be in quasi-steady state in an atomic CR model. For DS through the singlet states the cross sections of Fujimoto et al.~\cite{Fujimoto1989} and Sawada et al.~\cite{Sawada1993} are used. The fourteen channels (table~\ref{tab:channels}) are complete paths with fixed final products, classified by the net number of protons produced per molecule destroyed: MAR (negative), molecule-activated dissociation (MAD, zero), molecule-activated ionization (MAI, positive) and dissociation without an intermediate ion (zero).

\tightpar MAR is the sum of two channels of table~\ref{tab:channels}: CX followed by DR (channel 5) and DA followed by MN (channel 6), in both cases with both atoms ending in the ground state. If the excited atom left by the DR or the MN of these paths is ionized again, the net number of protons does not change and the path counts as MAD (channels 4 and 7). The effective DR of AMJUEL (H.4 2.2.14, its section and reaction number) counts in the same way; its effective DE (H.4 2.2.12) contains the part of DR whose excited fragment is ionized~\cite{AMJUEL}. Classifications by the molecular path alone, such as that of CRUMPET~\cite{Holm2021}, count every DR as MAR, which would make our MAR through CX 1.45--5.28 times as large at 1.6--10~eV (population average of section~\ref{sec:example}, $10^{19}$--$10^{20}$~m$^{-3}$).

The ion is formed by ION or CX (entrance process $P$) from level $i$ of the molecule in the levels $w=(v',N)$, where $N$ is the rotational quantum number of the ion without the electron spin (written $N^+$ in the companion paper). The distribution over these levels, $s_P(w)$ with $\sum_w s_P(w)=1$, follows from the Franck--Condon factors for ION and from the state-to-state cross sections for CX. The quasi-steady populations per ion formed, $y_w=n_wn_e/R_P$ in s\,cm$^{-3}$ ($n_w$ the density of the ions in level $w$, $R_P$ the rate of formation of the ion per unit volume), follow from
\begin{equation}
\Big(k^\mathrm{DR}_w+k^\mathrm{DE}_w+k^\mathrm{DI}_w+\sum_{u\ne w}k^\mathrm{VE}_{w\to u}\Big)y_w-\sum_{u\ne w}k^\mathrm{VE}_{u\to w}\,y_u=s_P(w),\label{eq:qss}
\end{equation}
\tightpar with the electron-impact rate coefficients of DR, DE, DI and the rovibrational transitions (VE) of the ion ($n_e$ cancels). The ion is formed in the rotational state of the parent ($N=J$): electron removal and fast proton collisions hardly change the nuclear rotation, whereas slow CX through a long-lived H$_3^+$ complex need not conserve it, which the tests of the rotation in table~\ref{tab:conditions} bound. Collisions of the ions with atoms and molecules depend on the densities $n_\mathrm{H}$ and $n_{\mathrm{H}_2}$ of these relative to $n_e$ and are left out of the tables; section~\ref{sec:use} gives correction tables for them. The rate coefficient of a channel $c$ that starts with the entrance process $P$ is
\begin{equation}
k_c(i)=k_P(i)\sum_{w}y_w\sum_{j}k^{j}_w\,\eta_{c,j}(T_e,n_e),\label{eq:kc}
\end{equation}
\tightpar where $j$ runs over the final states of the destruction of the ion (DR into H(1s)+H($n$) for each $n$, DR into H(2)+H($n$), DE into H(1s) or an excited atom + H$^+$, DI) with rate coefficients $k^j_w$, and $\eta_{c,j}$ is the probability, from the atomic CR model at the same $T_e$ and $n_e$, that the atoms of $j$ end as channel $c$ requires. DS and DA are treated in the same way. Since $\sum_w y_w\sum_j k^j_w=1$ and the $\eta_{c,j}$ of one entrance process add to 1,
\begin{equation}
\sum_{c\in P}k_c(i)=k_P(i),\qquad \sum_c n_{(c)}\,k_c(i)=n_e\big(k_\mathrm{DS}+k_\mathrm{ION}+k_\mathrm{DA}\big)+n_{\mathrm{H}^+}k_\mathrm{CX},\label{eq:sum}
\end{equation}
with $n_{(c)}$ the density of the column ``$\times$'' of table~\ref{tab:channels}: the channels split the entrance rate coefficients without loss or double counting. MAR through CX is thus set by the CX and its $v'$, the share of DR in the destruction of the ion, and the survival of the excited DR fragment, which falls with density. The split of DA into MN (channel 6 with both atoms in the ground state, channel 7 with one ionized) and detachment (channel 10) is that for $n_{\mathrm{H}^+}=n_e$; where $n_{\mathrm{H}^+}\neq n_e$ (impurities, D-T mixtures) the MAR frequency per molecule is $n_{\mathrm{H}^+}k_5+n_ek_6'$, the sum of its paths through CX and through DA, with
\begin{equation}
k_{6,7}'=k_{6,7}\,b'/b,\quad k_{10}'=k_{10}\,(1-b')/(1-b),\quad b=\frac{k_6+k_7}{k_6+k_7+k_{10}},\quad b'=\frac{rb}{rb+1-b},\quad r=\frac{n_{\mathrm{H}^+}}{n_e}.\label{eq:bprime}
\end{equation}
\tightpar This is exact for DA through the $^2\Sigma_u^+$ resonance and, for $r<1$, $T_e\le10$~eV and $n_e\le10^{21}$~m$^{-3}$, within 2.3\% for DA through the Rydberg resonance.

\begin{table}
\caption{Channels of the tables. Rate coefficients are per molecule in the initial level, multiplied by the density in the column ``$\times$''; $\Delta N_{\mathrm{H}^+}$ is the net number of protons produced per molecule destroyed. DS: dissociation by electron impact without ionization; ION: ionization; DA: dissociative attachment; DR, DE, DI: dissociative recombination, excitation and ionization of H$_2^+$; MN: mutual neutralization; CX: charge exchange; H($n$): atom with the principal quantum number $n$. Diss: dissociation without an intermediate ion; MAD, MAI, MAR: molecule-activated dissociation, ionization and recombination ($\Delta N_{\mathrm{H}^+}=0$, $>0$, $<0$). Protons are counted after the excited atoms are followed. $^a$Channel 8 contains, besides DE of the ion formed by ionization, the direct ionization into the $1s\sigma_g$ continuum, which has the same products (H + H$^+$). MAR is the sum of channels 5 (through CX and DR) and 6 (through DA and MN) for $n_{\mathrm{H}^+}=n_e$; for other proton densities see eq.~(\ref{eq:bprime}).}\label{tab:channels}
\centering\footnotesize
\begin{tabular}{rllrp{0.42\linewidth}l}
\toprule
& name & $\times$ & $\Delta N_{\mathrm{H}^+}$ & path & category\\
\midrule
0 & DS ground & $n_e$ & 0 & DS, H($n$) ends in the ground state & Diss\\
1 & DS ion & $n_e$ & $+1$ & DS, H($n$) ionized (or DA ending as H(1s) + H$^+$) & MAI\\
2 & ION DR ion & $n_e$ & $+1$ & ION $\to$ H$_2^+$ $\to$ DR, one atom ionized & MAI\\
3 & ION DR ground & $n_e$ & 0 & ION $\to$ DR, both atoms in the ground state & MAD\\
4 & CX DR ion & $n_{\mathrm{H}^+}$ & 0 & CX $\to$ DR, one atom ionized & MAD\\
5 & CX DR ground & $n_{\mathrm{H}^+}$ & $-1$ & CX $\to$ DR, ground state & MAR\\
6 & DA MN ground & $n_e$ & $-1$ & DA $\to$ MN, ground state & MAR\\
7 & DA MN ion & $n_e$ & 0 & DA $\to$ MN, H($n$) ionized & MAD\\
8 & ION H2pDE$^a$ & $n_e$ & $+1$ & ION $\to$ DE of H$_2^+$, or directly into the $1s\sigma_g$ continuum (H + H$^+$) & MAI\\
9 & CX H2pDE & $n_{\mathrm{H}^+}$ & 0 & CX $\to$ DE of H$_2^+$ & MAD\\
10 & DA detach & $n_e$ & 0 & DA $\to$ electron detachment & MAD\\
11 & ION H2pDI & $n_e$ & $+2$ & ION $\to$ DI of H$_2^+$, or DR to H(2)+H($n$) or DE to H($n\ge2$) + H$^+$ with all atoms ionized & MAI\\
12 & CX H2pDI & $n_{\mathrm{H}^+}$ & $+1$ & CX $\to$ DI of H$_2^+$, or DR to H(2)+H($n$) or DE to H($n\ge2$) + H$^+$ with all atoms ionized & MAI\\
13 & DS triplet & $n_e$ & 0 & DS through the triplet states, 2H(1s) & Diss\\
\bottomrule
\end{tabular}
\end{table}

\subsection{Temperatures, grids and rotation}\label{sec:temp}\label{sec:rot}
Inside the model $n_{\mathrm{H}^+}=n_e$. CX is averaged at the relative temperature $T_\mathrm{rel}=(m_\mathrm{mol}T_i+m_\mathrm{ion}T_\mathrm{mol})/(m_\mathrm{ion}+m_\mathrm{mol})$, with $T_i$ and $m_\mathrm{ion}$ the temperature and mass of the plasma ions (protons for H$_2$) and $T_\mathrm{mol}$ and $m_\mathrm{mol}$ those of the molecules; for H$^+$ + H$_2$ it is $(2T_i+T_\mathrm{mol})/3$. The main tables of all six molecules use $T_\mathrm{rel}=2T_e/3$, not $T_e$: for H$_2$, D$_2$ and T$_2$ with their own ions this is $T_i=T_e$ with molecules from the wall ($T_\mathrm{mol}\to0$); for HD, HT and DT it is the same $T_\mathrm{rel}$ but not the same $T_i$ ($T_i=T_e$ is $T_\mathrm{rel}/T_e=3/4$ for HD + H$^+$, 4/5 for HT + H$^+$ and 5/7 for DT + D$^+$). Tables for $T_\mathrm{rel}/T_e=0.05$--3 are provided. A parallel proton flow at Mach number $M$ acts on CX like a relative Maxwellian at
\begin{equation}
T_\mathrm{eff}=T_\mathrm{rel}+\tfrac{2}{9}M^2(T_e+T_i)\label{eq:teff}
\end{equation}
\tightpar (for H$^+$ + H$_2$, D$^+$ + D$_2$ and T$^+$ + T$_2$; for other pairs $\frac29$ becomes $m_\mathrm{mol}/[3(m_\mathrm{ion}+m_\mathrm{mol})]$; the error is within 8\% at 1--10~eV for $M\le1$ and is 15\% for $v=0$ at 0.63~eV and $M=1$). The grids are $T_e=0.1$--$10^4$~eV (ten points per decade) and $n_e=10^{16}$--$10^{21}$~m$^{-3}$; rate coefficients are in \cms. The range of validity is smaller: $n_e=10^{18}$--$10^{21}$~m$^{-3}$ (below $10^{18}$~m$^{-3}$ the assumed statistical population of the $l$ sublevels does not hold) and $T_e$ up to 14.7~eV, the end of the molecular-ion data, from 0.3~eV for H$_2$, 0.5~eV for D$_2$ and T$_2$ and 1~eV for HD, HT and DT, the lower ends of the companion data; outside it the values are extrapolated or indicative. The $(v,J)$ table of H$_2$ covers the 301 levels ($J\le31$) for which the data of ref.~\cite{NIFS73} for dissociative attachment (DA) are given; the tables of the isotopologues are for $J=0$. The rotation of the molecule enters each process as far as the data allow. For DA through the $^2\Sigma_u^+$ resonance of H$_2$ calculated data exist for each $(v,J)$~\cite{NIFS73}; those for the Rydberg resonance are not resolved in $J$. For CX and ionization we know of no published state-to-state cross sections resolved in $J$ at the energies needed; the $J=0$ cross sections are used at a collision energy increased by the difference between the rotational energies of the molecule and the ion. At low $v$ and high $J$ the CX may be larger than this gives. In a test in which the CX of the tables is multiplied, level by level, by factors that cover the rise with $J$ in our preliminary calculations (unpublished, not part of the record) and that we estimated where these are missing, the population-averaged MAR becomes up to about 1.6 times as large for H$_2$ and 1.7 times for D$_2$. DS is taken as independent of $J$. The ion is formed in $N=J$, and its quasi-steady state is solved with data resolved in $N$. The main $J=0$ tables thus form the ion in $N=0$, after which electron collisions redistribute its rotation.

\section{Atomic and molecular data}\label{sec:data}
\subsection{Molecular ions}\label{sec:mqdt}
\tightpar From the companion data set~\cite{ZenodoPaper1} we take, level by level, the DR of its reflecting-box model, its composite DE (resonant MQDT DE plus direct excitation) and the rovibrational transitions of the ion, and solve for the quasi-steady populations over $(v',N)$ ourselves (eq.~(\ref{eq:qss})). For the ion formed by ionization of H$_2(v=0)$ with $N$ at 1000~K our electron destruction agrees to within 2\% with the same balance solved by the code of the companion data set (its averages are part of our record). The companion paper also gives the DR of an outgoing-wave model, a sensitivity test computed at seven rotational levels and not a second level-resolved set; with it MAR of $v=0$ and 4 changes by factors of 1.05--1.18 at 0.63--16~eV and $10^{19}$--$10^{20}$~m$^{-3}$, inside our range of the DR (the factors of single levels are indications only~\cite{Paper1}).

\tightpar We depart from the recommendations of the companion paper in the following points: the computed vibrational and rotational transitions of the ion are used at all $T_e$; the ion is formed in the rotational state of its parent and not with the average over a rotational temperature of 1000~K; the range of DE extends between the two classes of measurements; and the range of the DR of single levels, which the companion paper states for $1\le v\le6$, is applied to every level $v'\ge1$. The vibrational transitions of the ion are recommended as single data only below 1~eV (they may be up to 10 times too small above); our Monte Carlo samples factors from 1/6 to 6 below 1~eV, the range of the companion paper, and from 1/6 to 10 above. For HD$^+(v=0)$ the DR agrees with three storage-ring experiments partly because choices were made after comparison with them~\cite{Paper1}, so that this agreement is not an independent test.

\tightpar The range of validity follows from the ion data. Above 14.7~eV they are continued with the temperature dependence of the fits of Janev et al.~\cite{Janev2003}. The companion paper gives its reference value of the DR (a mean of two groups of experiments, defined at the end of this section) only from $T_e=0.3$~eV for H$_2^+$, 0.5~eV for D$_2^+$ and T$_2^+$ and 1~eV for HD$^+$, HT$^+$ and DT$^+$; the levels that it did not recompute on its fine energy grid (all levels of HD$^+$, HT$^+$ and DT$^+$, those with $N\ge24$ of H$_2^+$ and $N\ge33$ of D$_2^+$, and the upper vibrational levels of the lower $N\ge1$ of the homonuclear ions) are not converged at $T_e\le1$~eV, and it keeps the model values of all levels, indicative at $T_e\le1$~eV. Our tables continue to 0.1~eV with these values, which are indicative below the limit of the ion concerned, and the numbers quoted in this paper are for $T_e\ge0.3$~eV. Our central tables take the size of the DR of every ion from H$_2^+$ (section~\ref{sec:iso}), so that below these limits the data of the heavier ions enter their tables only through the distribution of DR over the levels and through DE, a minor channel there; the HD, HT and DT tables are therefore indicative below 1~eV, as the data that they use are.

\paragraph{The $n$ distribution of DR}\tightpar The fractions of $n=2$, 3 and $\ge4$ in DR are adjusted rather than computed: the companion paper adjusts them to the fragments of HD$^+(v=0)$ measured at 7.74~eV~\cite{Zajfman1995,Paper1} and calls them, like the vibrational transitions of the ion above 1~eV, indicative; we use them outside that recommendation. The two measured distributions not used in the adjustment depart in opposite directions: at 9.21~eV its model gives 49\% in $n\ge4$ against the measured $28\pm7$\%, at 16.58~eV 39\% against 68\%. For the ions that CX forms in the tables, $n\ge4$ takes 0.09--0.28 of DR at 0.63--1~eV, 0.35--0.44 at 2.5~eV and 0.45--0.52 at 6.3--10~eV ($v=0$, 4, 8). Fragments in $n\ge4$ are ionized more easily than in $n=3$, so the $n$ distribution sets how steeply MAR falls with density. Since each measurement concerns one level at one energy above 7.7~eV, whereas the ions that matter here recombine at 0.3--10~eV, the centre stays that of the companion paper, and the uncertainty contains its shape: from the companion cross sections of $N=0$ we form the distributions without the transfer of five low dissociative states to $n+1$ that the adjustment introduced and with that transfer complete for all five, and the Monte Carlo draws the shape between these two ends with the model in the middle. A third shape, the measured/model ratio of $n\ge4$ applied as a function of the collision energy, hardly differs from the model below 3~eV.

\paragraph{The hot-beam branching}\tightpar An ion formed by CX contributes to MAR only if it recombines before an electron dissociates it, i.e.\ with the probability DR/(DE+DR). One storage-ring experiment, on a vibrationally hot H$_2^+$ beam, measured this share without needing an absolute scale~\cite{Andersen1997}. The companion data give 0.69--1.1 times the measured share at 1--5~eV but only 0.50--0.51 times at 7--9~eV. The experiment cannot tell whether the DR is too small or the DE too large. We therefore keep the companion data as the centre, include both possibilities in the uncertainty (section~\ref{sec:uncert}) and give, as an alternative, tables in which the DR of $v\ge1$ is changed to match the measured share.

\tightpar Two other values concern the size of the DR. The absolute scale of the same experiment, rescaled to the three-ring scale of HD$^+$, lies below the companion data by a factor $G$ of 2.78--2.01~\cite{Paper1}; we take this as the lower end of the DR of $v\ge1$, about 1.6 times lower than the lower end the companion paper gives on its own scale, so that the range covers both scales. The companion paper also gives, for orientation and not as a recommended value, a reference value of the DR averaged over the Franck--Condon distribution at formation, the geometric mean of the two groups of experiments (1.34--1.48 times its model average of H$_2^+$ at 0.3--10~eV); it is not an effective rate coefficient of a plasma, and the companion paper gives no factor to rescale the levels to it: the tables keep the model values of the levels, and the reference value lies inside our range of the DR.

\subsection{Charge exchange}\label{sec:cx}
\tightpar The CX cross sections combine three sources: the state-to-state quantum calculation of Krsti\'c~\cite{Krstic2002} ($v=0$--14, 0.6--9.5~eV in the centre of mass; semiclassical above~\cite{Krstic2005}), the only one that gives the $v'$ distribution for all $v$; the vibronic close coupling of Errea et al.~\cite{Errea2007} for $v=0$--5 above 10~eV; and measurements, which exist for $v=0$ only~\cite{Urbain2013,Holliday1971,Schlier1987,Phelps1990}. For $v=0$ the total cross section is taken from the measurements, each continued by the data of Urbain et al.\ at higher energy: the combinations are A (Phelps), B (D$^+$ + D$_2$ of Schlier et al.\ at the same centre-of-mass energy), Bs (the same $\times1/\sqrt2$) and C (H$^+$ + H$_2$ of Holliday et al.). The central curve is the geometric mean of B and Bs above 2.5~eV, i.e.\ the D$^+$ + D$_2$ data mapped onto H$_2$ with a rate coefficient scaled as $\mu^{-1/4}$, $\mu$ being the reduced mass of the pair relative to that of H$^+$ + H$_2$ (an assumption), and near threshold its geometric mean with C, the only H$^+$ + H$_2$ measurement there. For $v\ge1$ the cross sections are those of Krsti\'c (above 12~eV in the laboratory, for $v=1$--5, Errea et al.). The measurements of $v=0$ lie above the calculation of Krsti\'c by $g_0=1.00$--1.71 (through the mapping above 2.5~eV), but CX of $v=0$ is endothermic near its threshold, that of $v\ge4$ exothermic and nearly resonant, and nothing shows that the two err by the same factor; $g_0$ is no evidence on $v\ge1$.

\begin{figure}[t]
\centering\includegraphics[width=0.94\linewidth]{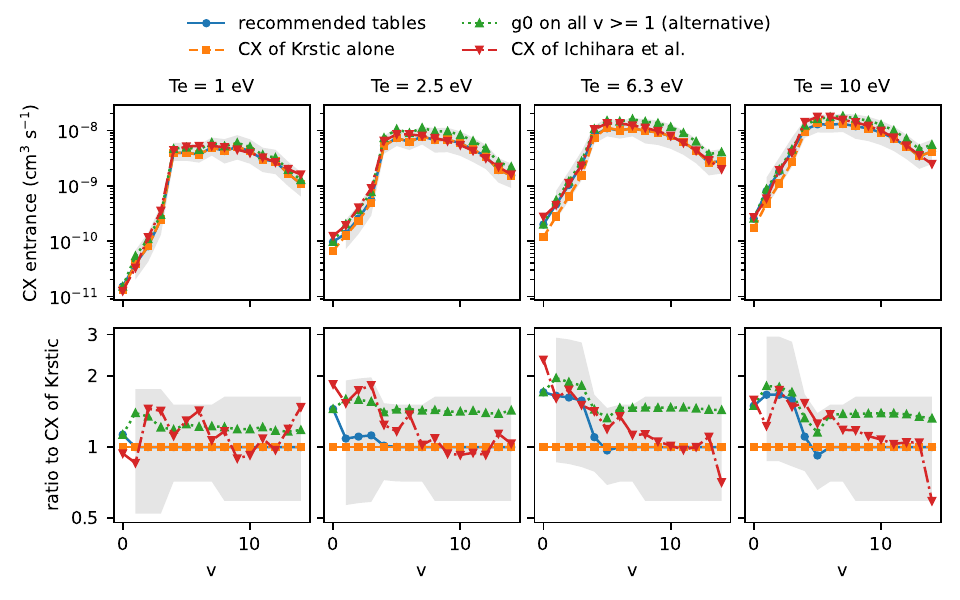}
\caption{CX entrance rate coefficient of H$_2(v,J=0)$ (sum of the channels that start with CX, numbers 4, 5, 9 and 12 of table~\ref{tab:channels}, per proton density, relative temperature $T_\mathrm{rel}=2T_e/3$) against the vibrational level $v$ (upper row) and its ratio to that of Krsti\'c alone (lower row): tables (the measurements for $v=0$; Krsti\'c for $v\ge1$, except Errea et al.\ for $v=1$--5 above 12~eV in the laboratory), Krsti\'c alone, the CX of all $v\ge1$ multiplied by $g_0$ (the ratio of the measurements to Krsti\'c for $v=0$) and the CX of Ichihara et al.; grey: the range of the Monte Carlo for $v\ge1$ (section~\ref{sec:uncert}).}\label{fig:cxentr}
\end{figure}

\tightpar For $v\ge1$ two calculations remain. They differ by up to a factor of two in both directions, with no simple pattern in $v$ or $T_e$ (figure~\ref{fig:cxentr}, lower row): the trajectory-surface-hopping CX of Ichihara et al.~\cite{Ichihara2000,IchiharaAPID2001} lies 0.52--1.76 times the tables for $v=1$--3, 1.01--1.51 for $v=4$--7 and 0.59--1.64 for $v\ge8$ at 0.63--10~eV. The close coupling of Errea et al., which starts at 10~eV in the laboratory, lies above Krsti\'c where both exist. Krsti\'c treats the rotation in the sudden approximation, which holds for direct collisions (passage time 0.07--0.26 of the rotational period of H$_2$ at 0.6--2~eV) but not through the long-lived H$_3^+$ complex of the 4.4~eV deep well; Ichihara et al.\ treat the nuclei classically, which misses thresholds and quantization. Nothing at 0.6--2~eV decides between them, and the CX may also lie outside the two. In our preliminary quantum wave-packet calculations for H$_2$ in $J=0$ the CX of $v=3$ is about twice (1.8--2.0 times) that of the tables at relative temperatures of 1--1.7~eV, above the upper end of the spread of the two calculations for $v=1$--3 (1.76). At the same temperatures that of $v=1$ and 2 is 1.3--2.0 times the tables, depending on how the cross sections are continued to higher collision energies, so that it remains open whether it reaches this upper end, and that of $v=4$ and 5 is 1.1--1.25 times, inside the spread. With this preliminary CX for $v\le5$ the population-averaged MAR of H$_2$ changes by at most about 15\% at $T_e=0.63$--1.6~eV (central values 0.95--1.15 times those of the tables); at 0.63 and 1~eV, where the two were compared, the central values lie within the range of the input uncertainty. With the preliminary rise of CX with $J$ (section~\ref{sec:rot}) included as well, MAR becomes 1.14--1.33 times that of the tables; at fixed populations, for which the range is given, its central value at 0.63~eV without transport then lies above the 16--84\% range. At higher temperatures the change is not yet determined, because collision energies above the computed ones matter there. These calculations are unpublished, rest on a single set of potential energy surfaces and are not part of the record; neither the tables nor the distribution of the uncertainty contains them. The tables keep Krsti\'c, the only calculation that gives the $v'$ distribution, which MAR depends on, for all $v$; the Monte Carlo is centred on the geometric mean of the two calculations and spans both (section~\ref{sec:uncert}), and the tables with $g_0$ on all $v\ge1$ and with the CX of Ichihara et al.\ are alternatives.

\tightpar Below the first point of Krsti\'c (energy in the centre of mass $E_\mathrm{cm}\approx0.6$~eV) we extrapolate the exothermic pairs; this part carries at most 0.56 of the CX of $v=1$--14 at 0.63~eV, 0.34 at 1~eV, 0.19 at 1.6~eV and 0.10 at 2.5~eV (largest over the levels; medians 0.15, 0.08, 0.04 and 0.02). The cross sections of the endothermic pairs are taken to rise linearly from the threshold to their first computed point; with this part counted as well the medians are 0.22, 0.12, 0.07 and 0.03 and the largest values at $T_e\le1$~eV the same. We know of no published calculation that covers it: the collisions that form the H$_3^+$ complex break the sudden approximation, and the trajectory-surface-hopping table ends at the same energy. The Monte Carlo therefore varies both the form of the continuation (constant to $E^{-1/2}$) and its size (a factor of 2 either way on the extrapolated part, our estimate). Below $T_e\approx1$~eV the CX of $v\ge1$, and with it MAR, is therefore uncertain by more than the difference between the calculations, and below 0.3~eV the CX is not smooth in $v$ and indicates the order of magnitude only (figure~\ref{fig:cxentr}).

\subsection{Isotopologues}\label{sec:iso}
\tightpar For HD, HT, D$_2$, DT and T$_2$ the levels~\cite{INDC457}, the Franck--Condon factors of ionization and the molecular-ion data of the companion paper~\cite{Paper1} are those of each molecule, except that the short-range part of the rotational transitions of HD$^+$, HT$^+$ and DT$^+$ is interpolated from the homonuclear ions. The rate coefficients of the neutral molecule are those of H$_2$ at equal vibrational energy times an isotope ratio: for ionization and the triplet dissociation the ratio of the MCCC data, for DA (at $J=0$) that of the calculation of Celiberto et al.~\cite{Celiberto2001}; DA through the Rydberg resonance and the $v$ dependence of DA in the higher levels are taken from the D$_2$ calculation of Laporta et al.~\cite{Laporta2021}. The companion paper computes a smaller DR for the heavier ions but leaves the sign of the isotope dependence open, since the computed dependence varies with the model and the one measured ratio of D$_2^+$ to H$_2^+$ (about 1.4 near 1~eV for assumed populations~\cite{PeartDolder1973}) is 2.1 times the computed one; the tables of the isotopologues therefore have isotope-independent DR (the DR of every level of the heavier ion times the ratio of the Franck--Condon averages of H$_2^+$ and that ion), and the computed mass dependence is an alternative.\par\tightpar CX is the rate coefficient of H$_2$ at the same temperature and vibrational energy~\cite{JanevReiter2018} times $\mu^{-p}$, where the exponent is $p=1/4$ for $v=0$, near the measured ratios of D$^+$ + D$_2$ to H$^+$ + H$_2$ (0.76--0.93), and $p=1/2$, the velocity scaling (the same cross section at the same collision energy), for $v\ge1$. The ratios for $v=0$ were measured above 2.5~eV in the centre of mass. Below, where the molecules of a detached divertor collide, we know of no published result that constrains the scaling, and its sign is open: near the threshold of the endothermic CX of $v=0$ the threshold of the heavier molecule lies 0.04~eV higher, which the tables do not contain because the scaling is uncertain by more than this (a Boltzmann factor of about 0.92 for D$_2$ at $T_e=0.63$~eV), and the slower collision is more adiabatic; both lower its CX ($p>1/2$), whereas CX of the exothermic levels passes avoided crossings of the H$_3^+$ surfaces, where the slower heavier pair may follow the transfer path more often than the velocity scaling gives ($p<0$).\par\tightpar For the isotope ratios we therefore draw $p$ uniformly in $-1/4$--1 for all levels (D$_2$: CX 0.50--1.19 times that of H$_2$ at the same temperature). This range is our estimate: we know of no published calculation or measurement that constrains it below 2.5~eV, and what follows from it (the width of the isotope ratios and the precision needed to decide them) is conditional on it. For relative temperatures below about 1~eV the CX ratio of D$_2$ to H$_2$ may be smaller than the lower end of this range, 0.50: in our preliminary calculations (unpublished, uncertain at these temperatures and not part of the data record) it falls to around 0.35, and may be lower still at the lowest temperature calculated. With a ratio of 0.35 the population-averaged MAR of D$_2$ at $T_e=0.63$ and 1~eV would be 0.79--0.87 times the present value without transport and 0.48--0.79 times with a residence time of $10^{-5}$~s. In SOLPS-ITER the CX coefficient of D$_2$ is by default that of H$_2$ taken at half the temperature, which lowers it by about two orders of magnitude in detached conditions and gives too few D$_2^+$~\cite{Verhaegh2023}. This excludes so strong a reduction; it does not distinguish between the values of $p$ in our range.\par\tightpar The DR of the heavier ion is drawn with the sign of its isotope dependence open: median at isotope independence (the tables), half of the probability towards the computed mass dependence (down to 1/1.6 of it) and half towards the measured ratio (up to 3 times it), log-uniform on each side.\par\tightpar The molecules of a D-T plasma are taken as D$_2$:DT:T$_2$ = 1:2:1, the composition of random pairing that isotope exchange and recombination of a mixed surface population drive towards (for tungsten, Eley--Rideal and hot-atom recombination of mixed isotopes~\cite{Petuya2015b,Galparsoro2025}), and 1:0:1 as the limit without them; the vibrational population of D$_2$ is computed, those of DT and T$_2$ are mapped from it at equal vibrational energy.

\section{Results}\label{sec:results}
\subsection{\texorpdfstring{Channels and the dependence on $v$ and the CX temperature}{Channels and the dependence on v and the CX temperature}}\label{sec:trel}
\begin{figure}
\centering\includegraphics[width=0.95\linewidth]{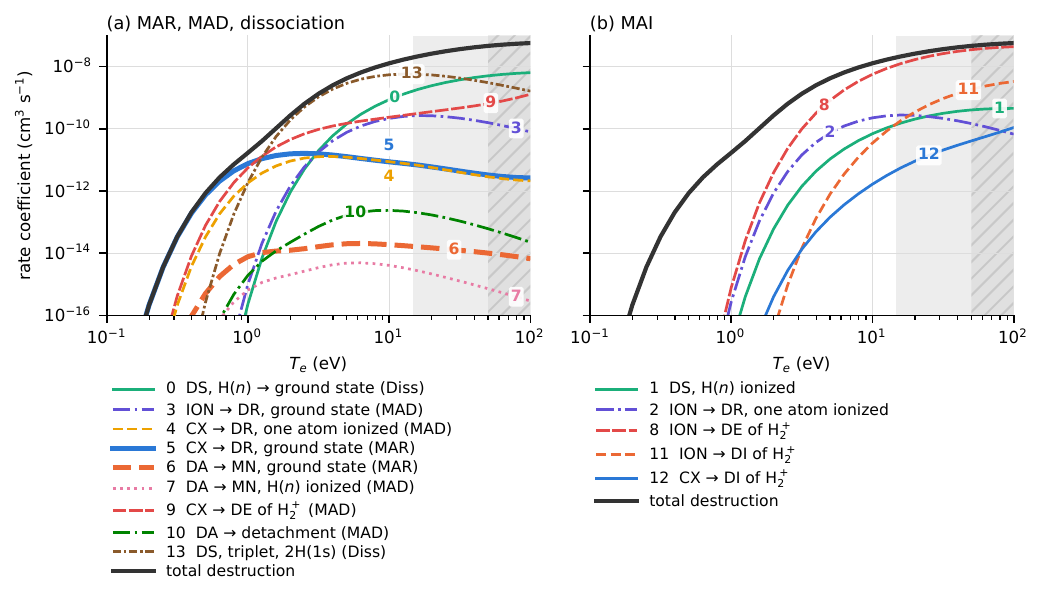}
\caption{Channel rate coefficients of H$_2$ in its lowest vibrational and rotational level ($v=0$, $J=0$; recommended tables, electron density $n_e=10^{19}$~m$^{-3}$, relative temperature of the CX $T_\mathrm{rel}=2T_e/3$): (a) channels without net ionization (MAR thick; MAD and dissociation), (b) ionizing channels (MAI). CX channels per proton density, the others per electron density. Shaded: H$_2^+$ data extrapolated ($T_e>14.7$~eV); darker: CX extrapolated ($T_e\ge50$~eV). The numbers on the curves and in the legend, the abbreviations and the categories are those of table~\ref{tab:channels}; channels 4 and 5 nearly coincide above 5~eV.}\label{fig:channels}
\end{figure}

\begin{figure}[t]
\centering\includegraphics[width=0.62\linewidth]{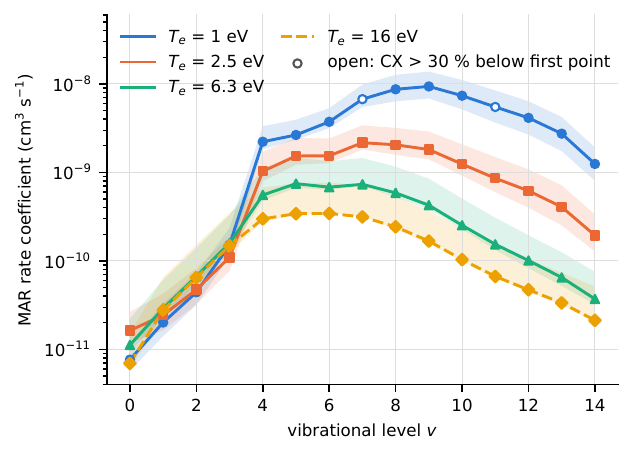}
\caption{MAR rate coefficient (through CX and DR and through DA and MN, channels 5 and 6 of table~\ref{tab:channels}, $n_{\mathrm{H}^+}=n_e$) versus the vibrational level $v$ (rotational level $J=0$, $n_e=10^{19}$~m$^{-3}$). Lines: tables; bands: 16--84\% of the Monte Carlo (section~\ref{sec:uncert}); dashed, 16~eV: ion data extrapolated; open symbols: more than 30\% of the CX rests on cross sections continued below the first point of Krsti\'c.}\label{fig:marv}
\end{figure}

\tightpar MAR is carried by CX of excited molecules. Below 1~eV the ground level is destroyed mainly by CX (89\% at 1~eV, figure~\ref{fig:channels}), of which 51--87\% ends through MAR at 0.5--1~eV ($10^{19}$~m$^{-3}$). MAR depends strongly on $v$ (figure~\ref{fig:marv}): at 2.5~eV it rises from $1.6\times10^{-11}$~\cms{} for $v=0$ to $2.2\times10^{-9}$~\cms{} for $v=7$, as CX becomes exothermic and the H$_2^+$ formed in high $v'$ recombines efficiently. This known mechanism~\cite{Krasheninnikov1997,Pigarov1996} rests for $v\ge1$ on calculations without measurement. Because CX of the low levels is endothermic, their MAR depends strongly on $T_\mathrm{rel}$ (table~\ref{tab:conditions}); that of $v=4$ changes only by 0.66--1.42 between $T_i=T_e/2$ and $2T_e$ and for $M=1$ or hot molecules.

\subsection{Density}\label{sec:dens}
\begin{figure}[t]
\centering\includegraphics[width=0.85\linewidth]{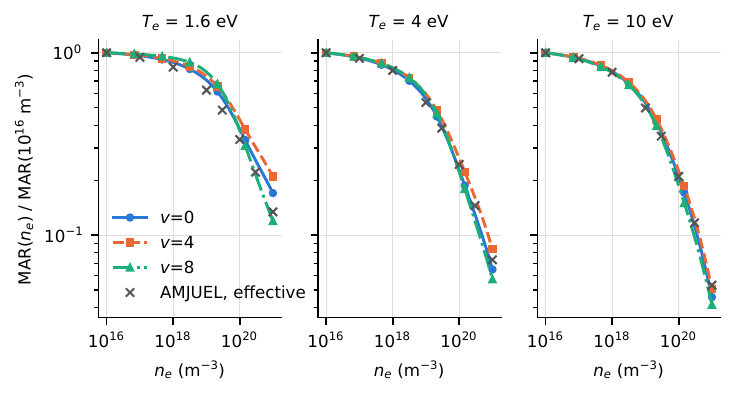}
\caption{MAR ($n_{\mathrm{H}^+}=n_e$) relative to its value at $10^{16}$~m$^{-3}$ (statistical sublevels of the orbital quantum number $l$ assumed) versus electron density for the vibrational levels $v=0$, 4 and 8 at electron temperatures $T_e=1.6$, 4 and 10~eV (tables, $J=0$), and the effective MAR of AMJUEL (H.4 3.2.3r + 2.2.17r, per molecule; crosses).}\label{fig:marne}
\end{figure}

\tightpar MAR decreases from low density on. The share DR/(DE+DR) of the ions does not depend on $n_e$ (it cancels in eq.~(\ref{eq:qss})); the density dependence comes entirely from the fate of the excited DR fragments, which are ionized before they decay (figure~\ref{fig:marne}). At $10^{19}$~m$^{-3}$ MAR is 0.52--0.79 of its low-density value, at $10^{20}$~m$^{-3}$ 0.19--0.43 and at $10^{21}$~m$^{-3}$ 0.041--0.21 ($v=0$, 4, 8; 1.6--10~eV; reference $10^{16}$~m$^{-3}$, below the range of validity, i.e.\ the limit of the model with statistical $l$ sublevels). The mechanism is not new: the effective MAR of AMJUEL from the model of Sawada and Fujimoto (H.4 3.2.3r + 2.2.17r) falls in nearly the same way, to 0.50--0.62, 0.21--0.33 and 0.05--0.13 at the same densities (figure~\ref{fig:marne}). What the tables add is its resolution in the vibrational level $v$ of the molecule and in the principal quantum number $n$ of the fragments of each ion state, and an uncertainty. The shape variants of the $n$ distribution (section~\ref{sec:mqdt}) change MAR by 0.99--1.07 at $10^{19}$~m$^{-3}$ and 0.84--1.96 at $10^{21}$~m$^{-3}$ ($v=0$, 4, 8, 1.6--10~eV). The large factor at $10^{21}$~m$^{-3}$ comes from the end without the transfer: more fragments stay in $n=2$, which electrons ionize less readily, so that at high density the shape of the $n$ distribution, not the mechanism, is the main uncertainty of the decrease. The Monte Carlo contains both this shape and a shift of up to a third of the DR between $n=2$ and $n\ge4$. Lyman opacity, which keeps the excited atoms in $n=2$ longer, makes the decrease steeper (Ly$\alpha$ escape factor 0.1: factors of 0.45--0.95 at $10^{20}$~m$^{-3}$; table~\ref{tab:conditions}). Statistical $l$ sublevels hold where the density matters: above about $10^{18}$~m$^{-3}$ ion collisions mix them faster than they radiate, and below it nearly all fragments in $n=3$ reach the ground state anyway.

\begin{figure}[t]
\centering\includegraphics[width=0.9\linewidth]{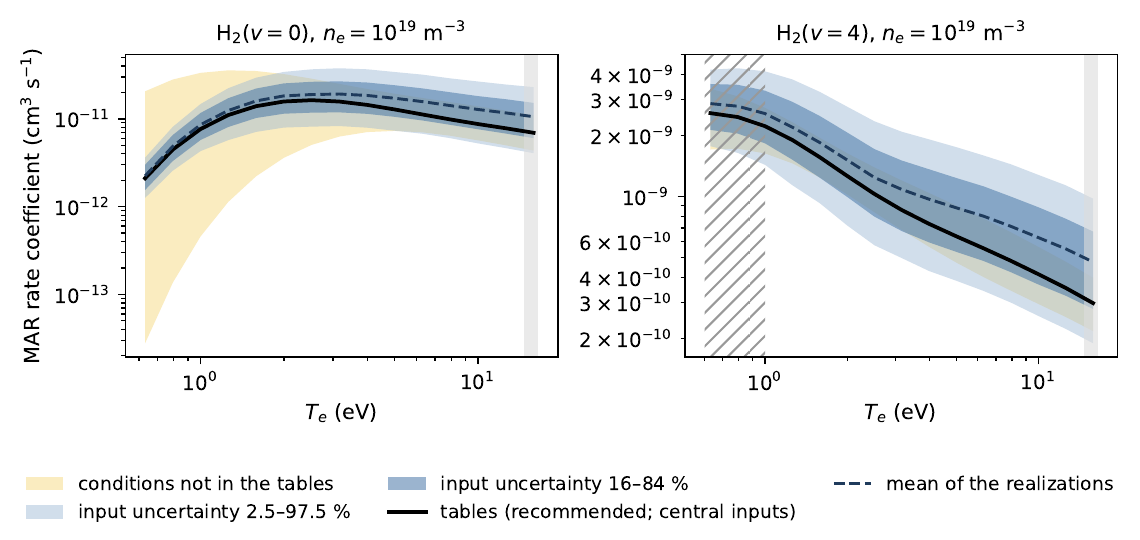}
\caption{MAR of H$_2$ in the vibrational levels $v=0$ and 4 (rotational level $J=0$, $10^{19}$~m$^{-3}$): tables (central inputs, recommended), mean table (the mean over the realizations of the uncertainty, section~\ref{sec:uncert}), input uncertainty (16--84\% and 2.5--97.5\%) and conditions not in the tables (ion temperature $T_i=0.5$--2\,$T_e$, Ly$\alpha$ escape factor 0.1). Hatched ($v=4$): CX in part extrapolated; grey: ion data extrapolated.}\label{fig:summary}
\end{figure}

\subsection{Isotopologues}\label{sec:isor}
\begin{table}
\caption{MAR of the ground level relative to H$_2$ at the same relative temperature $T_\mathrm{rel}=2T_e/3$ ($v=0$, $J=0$, $10^{19}$--$10^{20}$~m$^{-3}$; DT with D$^+$): without any isotope dependence of DR and CX (isotope-independent DR, $p=0$, with $p$ the exponent of the mass scaling of CX, section~\ref{sec:iso}), the tables (isotope-independent DR, $p=1/4$ for $v=0$) / with the computed DR mass dependence of the companion paper, and the 2.5--97.5\% range of the ratio, taken within each realization of the inputs, both signs of the isotope dependence of DR and $p=-1/4$--1 drawn. $^a$DT is indicative below 1~eV, where the companion paper gives no reference value for DT$^+$ (section~\ref{sec:mqdt}).}\label{tab:iso}
\centering\footnotesize
\setlength{\tabcolsep}{4pt}\begin{tabular}{@{}lcccccc@{}}
\toprule
 & \multicolumn{3}{c}{0.63--1.6~eV} & \multicolumn{3}{c}{2.5--10~eV}\\
 & none & tables & 2.5--97.5\% & none & tables & 2.5--97.5\%\\
\midrule
D$_2$ & 0.82--0.98 & 0.69--0.82 / 0.56--0.73 & 0.29--1.28 & 0.79--0.88 & 0.67--0.74 / 0.54--0.60 & 0.26--1.76\\
DT$^a$ & 0.78--0.97 & 0.65--0.80 / 0.49--0.68 & 0.25--1.21 & 0.76--0.85 & 0.63--0.70 / 0.47--0.54 & 0.23--1.64\\
T$_2$ & 0.76--0.97 & 0.57--0.74 / 0.40--0.60 & 0.17--1.24 & 0.72--0.82 & 0.55--0.63 / 0.38--0.44 & 0.15--1.54\\
\bottomrule
\end{tabular}
\end{table}
\tightpar The present data do not determine the isotope ratio of MAR (table~\ref{tab:iso}). Within one realization only the isotope dependence of DR and the exponent $p$ remain in the ratio. Without either (isotope-independent DR, $p=0$) the ratio of D$_2$ is 0.82--0.98 at 0.63--1.6~eV, from the levels and the data of the heavier molecule and its ion (DE, vibrational transitions, ionization, DA), not from a scaling assumption; the tables, which scale the CX of $v=0$ with $p=1/4$, lie somewhat below, and the computed DR mass dependence of the companion paper would lower the ratio further. With both open, the share of realizations with a ratio below 1 is 0.86--0.90 for D$_2$ at 0.63--1.6~eV, and the 2.5--97.5\% range reaches 1.28 (T$_2$: 0.87--0.95 and 1.24); at 2.5--10~eV it reaches 1.76. For D$_2$ CX contributes more than DR at 0.63 and 1~eV and as much at 1.6~eV (16--84\% at 0.63--1.6~eV: DR alone 0.47--0.96, CX alone 0.47--1.01). These widths follow from the estimated ranges of $p$ and of the DR factor (section~\ref{sec:iso}), and so does the answer to the question how well the isotope dependence would have to be known: for the 2.5--97.5\% range of the D$_2$ ratio to lie below 1 at 0.63--1.6~eV, with the truth at either the computed DR or isotope-independent DR and, for CX, at the ratio of the tables ($p=1/4$ for $v=0$), the isotope ratios of CX and DR must both be known to 10--17\% (one standard deviation; that of CX to 10--18\% even with DR exact), or that of DR to 36--62\% if CX were known exactly; at 2.5--10~eV both ratios are needed to 12--21\%, or DR to 18--33\% with CX exact. A measurement of the CX ratio alone would not suffice: with the present range of the DR ratio the 97.5\% point at 0.63--1.6~eV still reaches 1.06 with the CX ratio of the tables known exactly, and 1.14 with it known to 10\%. This precision depends on the true ratio itself: if the rate coefficient of CX has no isotope dependence ($p=0$), the requirement at 0.63--1.6~eV tightens to 1--8\% for both, or 7--34\% for DR with CX exact, so that the sign may not be decidable in practice; with $p=1/2$ 20--28\% for both suffices. The ground level rests on the CX of $v=0$ near its threshold and the population average on that of $v\ge1$; we know of no published measurement that constrains either below 2.5~eV, and the one measured DR ratio of D$_2^+$ to H$_2^+$ is for assumed populations. All these ratios are at the same $T_\mathrm{rel}$. At $T_i=T_e$ with cold molecules, where the heteronuclear pairs have another $T_\mathrm{rel}$ (section~\ref{sec:temp}), the tables give at 0.63--1.6~eV 1.13--1.59 for HD and 1.20--2.00 for HT (both with H$^+$) and 0.74--1.08 for DT with D$^+$, instead of 0.91--0.96, 0.86--0.94 and 0.65--0.80: near the threshold of the CX of $v=0$ the small shift of $T_\mathrm{rel}$ outweighs the mass scaling (HD, HT and DT indicative below 1~eV).

\section{Uncertainties}\label{sec:uncert}
\tightpar \textit{Definition.} An input is any of the atomic and molecular data that enter the calculation (a rate coefficient, a cross section or a distribution). By the estimated input uncertainty we mean the distribution of MAR when every input is drawn within ranges that we estimated from the evidence; its quantiles are conditional on these ranges and are not confidence intervals. We draw 2000 samples of all input factors (two seeds of 1000), the same for every point of the $J=0$ table of H$_2$ with $T_e\le100$~eV, so that each sample is a coherent realization of the whole table; the quantiles and the mean table (the mean over the realizations) use all 2000, and the record keeps the first 200 realizations. Each molecular-ion factor is drawn log-uniformly between the lower end and the calculation or between the calculation and the upper end, with probability 1/2 each, so that the calculation is the median. The factor on the DR of $v\ge1$ reaches up to $F=2.64$--2.78, which brings it to the older beam data; $F$ is indicative at $T_e\ge3$~eV, where it rests on a calculation and not on the measurements. This upper end is multiplied by the factor of the companion paper for the resonances at collision energies above 18~eV, which its model lacks: 1 at $T_e=5$~eV, rising to 1.07 at $T_e=10$~eV and 1.11 at 14.7~eV and above. The lower end is $1/G$ with $G=2.78$--2.01, which brings the DR to the rescaled hot-beam data; there the DE is lowered with the same random number. CX has a factor for $v=0$ (1/1.6--1.6, the spread of the measurements) and three correlated factors for the groups $v=1$--3, 4--7 and $\ge8$, drawn by the same two-piece rule around the geometric mean of the calculations of Krsti\'c and Ichihara et al.\ (1.09, 1.11 and 1.01 times the tables) between the lower and the upper of the two (0.52--1.76, 0.71--1.51 and 0.59--1.64 times the tables), i.e.\ the evidence is the two calculations themselves, except for the lower end of $v=4$--7: there both calculations lie at or above the tables, and we set it to 1/1.4; a common upper end of 2.5 and the centre at Krsti\'c are variants. The part of the CX below the first point of Krsti\'c has a further factor (1/2--2), and the form of its continuation is varied as well. The shape of the $n$ distribution of DR is drawn between its two ends (section~\ref{sec:mqdt}). The other inputs have these ranges, mostly our estimates: DR of each level $v\ge1$ in addition to the common factor, 0.648--5.29 at $T_e\le1$~eV and a factor of 2 either way from 2.5~eV; DR of $v=0$, a factor of 2.7 either way, with the upper end at 5.29 at $T_e\le1$~eV; DE, from the level of the hot-beam data to that of the fit of Janev et al., with a further factor of 2 either way per level; rotational transitions of the ion, 1/1.3--1.3 at $T_e\le0.5$~eV to 1--10 at $T_e\ge1$~eV; DA, MN and electron detachment of H$^-$, 0.5--2 each; ionization 1/1.1--1.1, DS through the singlet states 1/1.3--1.3 and through the triplet states 1/1.2--1.2; the atomic rates of $n\le5$, 1/1.3--1.3. No data determine the shape of these distributions, which we assumed. Table~\ref{tab:mcinout} lists what the Monte Carlo contains and what it does not.

\begin{table}
\caption{What the Monte Carlo contains, and the assumptions it does not contain with the factor on MAR of a variant or test (H$_2$, $J=0$). $\alpha$: a random number that tilts the distribution of the ion over its vibrational levels $v'$; $n$ and $l$: principal and orbital quantum numbers of an excited atom; $N$: rotational quantum number of the ion; $T_\mathrm{rot}$: rotational temperature of the parent molecules.}\label{tab:mcinout}
\centering\scriptsize
\begin{tabular}{@{}p{0.4\linewidth}p{0.55\linewidth}@{}}
\toprule
in the Monte Carlo & DR, DE, DI and vibrational and rotational transitions of the ion; CX of $v=0$ and of three groups of $v\ge1$; the tilt of the $v'$ distribution of CX ($\exp(\alpha v'/18)$, $|\alpha|\le1$); the form and the size of the CX below the first point of Krsti\'c; the $n$ fractions and the shape of the $n$ distribution of DR; DA, MN, electron detachment of H$^-$, ionization, DS; the atomic rates\\
\midrule
not in the Monte Carlo & factor on MAR\\
\midrule
the $n$ distribution as a function of the collision energy & 1.00--1.02 at $10^{19}$~m$^{-3}$ ($v=0$, 4, 8, 1.6--10~eV)\\
statistical $l$ sublevels & radiative decay of $n\ge3$ $\times0.5$ / $\times2$: 0.71--0.97 / 1.02--1.42 (a test that overstates the effect above $10^{18}$~m$^{-3}$)\\
ion formed in $N=J$; rotation of the parent & $T_\mathrm{rot}=1000$ / 2000 / 3000~K: 0.80--1.18 / 0.77--1.44 / 0.76--2.2 (all $v$, 0.63--10~eV; without a further rise of CX with $J$, section~\ref{sec:temp})\\
a common error of the $v'$ distribution of CX; CX below 0.6~eV in the centre of mass beyond a factor of 2 & not estimated; up to 0.56 of the CX of $v\ge1$ at 0.63~eV and 0.34 at 1~eV rests on the extrapolation\\
DA above 2.59~eV (extrapolated) & not estimated; DA carries more than 10\% of MAR at $10^{19}$~m$^{-3}$ for $v=6$ up to 4.0~eV, $v=7$ up to 6.3~eV and $v\ge8$ at all higher $T_e$\\
\bottomrule
\end{tabular}
\end{table}

\tightpar \textit{Size and where it applies.} For $v\le4$ at 2.5--6.3~eV and $10^{19}$--$10^{20}$~m$^{-3}$ the 16--84\% range of MAR is 0.63--2.4 (envelope of the 16 and 84\% points over these grid points; 2.5--97.5\%: 0.38--4.0), and 0.65--2.1 apart from CX, i.e.\ with each sample divided by the CX factor of its group of levels. It is 0.63--1.8 at 1--1.6~eV, where MAR matters most for detachment, and 0.49--3.1 at 2.5--6.3~eV and $10^{21}$~m$^{-3}$, where the $n$ fractions matter more; up to 12.6~eV the first range is 0.63--2.5. For D$_2$ (the isotope factors of the record) it is 0.51--3.1 at 2.5--6.3~eV and $10^{19}$--$10^{20}$~m$^{-3}$ and 0.41--3.8 at $10^{21}$~m$^{-3}$. For HD, HT and DT we give no uncertainty factors, and those of H$_2$, D$_2$ and T$_2$ have not been tested for them. 

\tightpar \textit{Which input matters.} The CX factor of the group of the level carries 0.38--0.60 of the variance of $\ln$~MAR for $v=1$--3 at 2.5--6.3~eV and $10^{19}$--$10^{20}$~m$^{-3}$, 0.19--0.32 for $v=4$ and 0.28--0.48 for $v=0$ (the measured CX of the ground level); the record gives this share at every grid point. We compare the single inputs by their rank correlation with MAR at 2.5--6.3~eV. The CX is the largest input for all $v\le4$ at $10^{19}$~m$^{-3}$ and for $v=1$--3 at $10^{20}$~m$^{-3}$. The share of the DR fragments in $n=2$ or $n\ge4$ is the largest input for $v=0$ and 4 at $10^{20}$~m$^{-3}$ (0.28--0.34 against 0.19--0.29 for the CX) and for all $v\le4$ at $10^{21}$~m$^{-3}$. The uncertainty is thus not that of the CX alone: apart from CX the range narrows only from 0.63--2.4 to 0.65--2.1. With other distributions of the CX factors of $v\ge1$, log-uniform within $1/W$--$W$, the range is 0.62--2.3 for $W=1.6$ and 0.47--3.0 for $W=3$.

\tightpar \textit{The recommended value.} We recommend the tables: they are computed with the central value of every input, the physically best-supported calculation, and they keep eq.~(\ref{eq:sum}) exactly, as every realization does. The uncertainty is given with them as factors of the quantiles and as the coherent realizations. The Monte Carlo distribution is not centred on the tables: the CX of $v\ge1$ is centred slightly above Krsti\'c (section~\ref{sec:cx}), and MAR responds asymmetrically to the molecular-ion data (a smaller DR comes with a smaller DE and leaves the branching nearly unchanged, a larger DR raises MAR). The median of MAR is 1.01--1.13 times the tables at 0.63--2~eV and 1.06--1.46 at 2.5--12.6~eV ($v\le4$, $10^{19}$--$10^{20}$~m$^{-3}$), and the tables lie at percentiles 36--49 and 21--45 of the Monte Carlo in the same two temperature ranges. The mean over the realizations, which the record gives for all channels, is for MAR 1.06--1.26 times the tables at 0.63--2~eV and 1.16--1.68 times at 2.5--12.6~eV. It is the expectation under the estimated distribution; it is given for sensitivity studies of a particle balance with the plasma held fixed, and like every statistic of the distribution it depends on the estimated ranges and their shape.

\section{Comparison with the treatments of edge codes}\label{sec:example}\label{sec:steps}
\tightpar Edge-plasma codes take MAR through H$_2^+$ from the single-process fits of Janev et al.\ (default reactions of EIRENE), from the CX of H2VIBR~\cite{H2VIBR} or AMJUEL H.2 3.2.3~\cite{Holm2022} with the effective destruction of H$_2^+$ of AMJUEL H.4 2.2.11, 2.2.12 and 2.2.14~\cite{Verhaegh2021}, or from the effective MAR coefficients of the model of Sawada and Fujimoto in AMJUEL (H.4 3.2.3r and 2.2.17r)~\cite{AMJUEL} (table~\ref{tab:compare}). The ranges given below are for $10^{19}$--$10^{20}$~m$^{-3}$ for the EIRENE-like treatment, for $10^{18}$--$10^{21}$~m$^{-3}$ for the effective MAR of AMJUEL and for $10^{19}$~m$^{-3}$ for the fits, unless another density is stated. The fits and the EIRENE-like treatment are our reconstructions in our own model and population, not outputs of edge codes: our implementation of Janev et al.~\cite{Janev2003} for CX and all H$_2^+$ data, and the CX of H2VIBR with the AMJUEL branching for the EIRENE-like treatment. The population is that of a zero-dimensional model, which solves for the populations of all bound levels $(v,J)$ of the molecule in a given local plasma with the destruction of the molecules from the $(v,J)$ tables, vibrational transitions by electrons (H2VIBR~\cite{H2VIBR} for $\Delta v=\pm1$, data of Biagi~\cite{LXCatBiagi} for $v=0\to2$ and 3, the calculation of Laporta et al.~\cite{Laporta2021} for the other multiquantum transitions) and by protons~\cite{Krstic2002}, rotational transitions by electrons, protons and neutrals, and the excitation of the singlet states followed by radiative decay. The one published value to compare with, the 1--4$\times10^{-18}$~\mts{} that Akkermans et al.\ give for the linear plasma device Magnum-PSI~\cite{Akkermans2020}, is reproduced only with the CX evaluated at 0.7~eV, below their central $T_e=1.2$~eV, i.e.\ for a lower ion temperature; our reconstruction then gives 1.5--3.3$\times10^{-18}$~\mts{} for vibrational temperatures $T_\mathrm{vib}=1000$--4000~K.

\begin{table}
\caption{Factor on MAR when a treatment is replaced by the tables (tables over treatment) or by the mean table (mean over treatment; not computed for the AMJUEL row, whose population differs), and the percentile of the treatment in the Monte Carlo. The first and third rows are our reconstructions of the treatments in our model and population, not outputs of the codes; AMJUEL: version of 13 January 2020, the current one at eirene.de on 2026-11-22. With $g_0$: the CX of the vibrational levels $v\ge1$ multiplied by the ratio $g_0$ of the measurements to the calculation for $v=0$ (upper CX alternative). Population: our zero-dimensional model without transport ($10^{19}$--$10^{20}$~m$^{-3}$); AMJUEL: per molecule in $v=0$ ($10^{18}$--$10^{21}$~m$^{-3}$); fits: $10^{19}$~m$^{-3}$.}\label{tab:compare}
\centering\scriptsize
\setlength{\tabcolsep}{3pt}\begin{tabular}{@{}p{0.2\linewidth}p{0.15\linewidth}p{0.2\linewidth}p{0.12\linewidth}p{0.13\linewidth}p{0.1\linewidth}@{}}
\toprule
treatment replaced & quantity & tables over treatment & with $g_0$ & mean over treatment & percentile of the treatment\\
\midrule
EIRENE-like: CX of H2VIBR, AMJUEL H.4 branching of H$_2^+$ & MAR through CX, population average, 1.6--10~eV & 0.59--0.85 & 0.68--1.01 & 0.79--1.21 & 36--83\\
effective MAR of AMJUEL (H.4 3.2.3r + 2.2.17r) & population-averaged MAR & 1.9--2.1 (0.63~eV), 0.80--0.92 (1.6--2.5~eV), 2.2--5.1 (6.3--10~eV) & 1.9--2.2, 0.87--1.0, 2.5--5.8 & -- & --\\
analytic fits of Janev et al.\ (CX and H$_2^+$ data) & MAR of single levels, $v\le9$, 2.5--6.3~eV & 0.37--0.69 ($v=0$: 0.37--0.46) & 0.37--0.96 & 0.47--0.93 ($v=0$: 0.47--0.54) & 64--99 ($v\ge1$), 96--99 ($v=0$)\\
\bottomrule
\end{tabular}
\end{table}

\tightpar At 1.6--10~eV the EIRENE-like treatment differs from the tables by less than the input uncertainty, the analytic fits often by more. The EIRENE-like value lies at percentiles 36--83 of our population average at 1.6--10~eV (200 realizations of the whole table), and with $g_0$ the sign of the difference is not determined. At 0.63~eV the difference exceeds the input uncertainty: the EIRENE-like value is 0.48 and 0.42 times ours at $10^{19}$ and $10^{20}$~m$^{-3}$, below the 2.5--97.5\% range (0.73--1.64 and 0.69--1.71). The tables give 0.37--0.69 times the MAR of the fits for $v\le9$ at 2.5--6.3~eV, the mean table 0.47--0.93; for $v\ge1$ the fits lie there in the upper part of the input uncertainty at $10^{19}$~m$^{-3}$ (percentiles 64--99; 71--100 with normal input distributions), for $v=0$ at percentiles 96--99, near the upper end of the 95\% range. Of the 54 grid points with $v=1$--9 at 1--10~eV they lie above the 84\% point at 30 ($10^{19}$~m$^{-3}$) and 34 ($10^{20}$~m$^{-3}$), and above the 97.5\% point at 4 ($v=2$ and 3 at 1.6 and 2.5~eV) and 8 ($v=1$--4 at 1--2.5~eV). The effective MAR of AMJUEL lies outside the uncertainty at 6.3--10~eV (0.20--0.45 times our average, below its 2.5\% point). At 1.6--16~eV the difference of the fits comes mainly from their DR, at 0.63~eV for most levels from their CX; for $v=0$ it also depends on the CX of $v=0$ in the tables, which follows the D$^+$ + D$_2$ data above 2.5~eV in the centre of mass.

\tightpar The difference from AMJUEL depends on temperature. The tables lie above the effective MAR of AMJUEL at 0.63~eV and from 4~eV on, and within 20\% of it at 1--2.5~eV in the conditions of AMJUEL ($T_i=T_e$, gas at 0.1~eV; 25\% with the gas at 0.3~eV of our population). This agreement hides two opposite differences: at 1.6--2.5~eV our MAR through CX is 0.53--0.69 times that of AMJUEL, because the CX of H2VIBR is larger than ours, and our MAR through H$^-$ 2.1--2.9 times. Above 6~eV the population and data of the model of Sawada and Fujimoto make the difference.

\section{Conditions of the tables and their corrections}\label{sec:use}
\tightpar The tables describe molecules at rest in a plasma with $T_i=T_e$ (HD, HT and DT: at the same $T_\mathrm{rel}=2T_e/3$, section~\ref{sec:temp}), optically thin Lyman lines, no heavy-particle reactions of the ions and a local, quasi-steady molecular ion. Table~\ref{tab:conditions} contrasts these conditions with those of a detached divertor and gives the factor on MAR and the correction. This factor can exceed the input uncertainty for the ion temperature, the vibrational population and the Lyman opacity. For the conversion into H$_3^+$ it can do so with $n_{\mathrm{H}_2}/n_e=1$ at $10^{21}$~m$^{-3}$, and with $n_{\mathrm{H}_2}/n_e=10$ already at $10^{19}$~m$^{-3}$. For the rotation of the parent, at rotational temperatures $T_\mathrm{rot}=2000$--3000~K, it does so for some levels at 0.63--1~eV (up to 2.2, for $v=2$ at 0.63~eV) and slightly for high levels at 4--10~eV. If the CX rises further with $J$, the factor at $T_\mathrm{rot}=3000$~K may reach 5.1. In application the uncertainty of MAR is set by how well these conditions are known, more than by the molecular data. We keep $T_i=T_e$, molecules at rest and $J=0$ in the main tables because none of these conditions has one typical value in a divertor, and give tables for each of them instead.

\begin{table}
\caption{Conditions of the tables, of a detached divertor, the factor on MAR when they differ and the correction provided. The divertor column follows TCV, MAST-U and JET~\cite{Verhaegh2021,Verhaegh2023MU,Kukushkin2017,Karhunen2022}; the ratio $T_i/T_e$ of the ion to the electron temperature is not measured there (nor in Magnum-PSI~\cite{Akkermans2020}), and the range 0.5--2 brackets the values assumed, so the size of the first row rests on this choice. pop.: average over the vibrational population of the zero-dimensional model; $\tau$: residence time of the molecules; $T_\mathrm{rot}$: rotational temperature; $\Lambda_\alpha$: escape factor of Ly$\alpha$.}\label{tab:conditions}
\centering\scriptsize
\setlength{\tabcolsep}{4pt}\begin{tabular}{@{}p{0.2\linewidth}p{0.12\linewidth}p{0.13\linewidth}p{0.38\linewidth}p{0.09\linewidth}@{}}
\toprule
condition & tables as they are & detached divertor & factor on MAR otherwise & correction\\
\midrule
ion temperature, $T_i=0.5\,T_e$ / $2\,T_e$ & $T_i=T_e$ & $T_i\gtrsim T_e$ & $v=0$: 0.01--0.65 (0.06--0.65 at 1--10~eV) / 1.5--9.8 (0.63--10~eV) & $T_\mathrm{rel}$ tables\\
parallel flow, $M=1$ & $M\ll1$ & $M\sim1$ near the target & $v=0$: 1.4--6.1; $v=4$: 1.2--1.3 (0.63--10~eV) & eq.~(\ref{eq:teff})\\
hot molecules, $T_\mathrm{rel}=T_e$ & molecules at rest & Franck--Condon and recycled molecules & $v=0$: 1.3--4.5; $v=4$: 1.1--1.2 (0.63--10~eV) & $T_\mathrm{rel}$ tables\\
vibrational population (pop.\ / its $v=0$) & codes that follow $v$ & set by transport & 4.2--9.1 at $10^{20}$~m$^{-3}$; 2.0--4.7 and 1.1--2.3 at $n_e\tau=10^{14}$, $10^{13}$~m$^{-3}$\,s (0.63--10~eV) & $v$ tables\\
rotational population of the parent, $T_\mathrm{rot}=1000$ / 2000 / 3000~K & $J=0$ & 500--3000~K & 0.80--1.18 / 0.77--1.44 / 0.76--2.2 (all $v$, 0.63--10~eV; without a further rise of CX with $J$) & $(v,J)$ tables\\
Lyman lines, $\Lambda_\alpha=0.1$ / 0.01 & optically thin & $\Lambda_\alpha\ll1$ & $v=0$, 4, 8, 0.63--10~eV: 0.45--0.95 / 0.08--0.74 at $10^{20}$~m$^{-3}$; down to 0.20 / 0.04 at $10^{21}$~m$^{-3}$ & Lyman tables\\
conversion into H$_3^+$, H$_2^+$ + H (upper / lower estimate) & $n_{\mathrm{H}_2}/n_e\lesssim0.1$ & $n_{\mathrm{H}_2}/n_e\approx0.4$--1 & pop., $10^{19}$--$10^{20}$~m$^{-3}$: 0.96--1.33 / 0.86--0.97 ($n_{\mathrm{H}_2}/n_e=0.4$), 0.99--1.82 / 0.78--0.95 (1), 1.09--5.85 / 0.53--0.73 (10); upper estimate up to 2.22 (0.4) and 3.93 (1) at $10^{21}$~m$^{-3}$ & eq.~(\ref{eq:h3corr})\\
relaxation and dissociation of H$_2^+$ by atoms, $n_\mathrm{H}/n_e=1$ / 10 & $n_\mathrm{H}/n_e\lesssim1$ & $n_\mathrm{H}/n_e\sim1$--10 & all $v$: 0.95--1.01 / 0.61--1.04 (0.44--1.09 for a dissociation probability 0--1) & eq.~(\ref{eq:h3corr})\\
H$^-$ + H (associative and collisional detachment) & not included & $n_\mathrm{H}/n_e\sim1$--10 & not estimated; it competes with MN and lowers the MAR through H$^-$ & none\\
mutual neutralization at $T_i=0.5\,T_e$ / $2\,T_e$ & H$^-$ + H$^+$ at $T_e$ & at $T_i$ & $v=8$, 12: 0.81--1.07 / 0.97--1.45 (0.63--10~eV) & none\\
transport of H$_2^+$ & travel short compared with gradient lengths & travel 0.56--10~cm & 0.71--1.19 (bound, one-dimensional example) & none\\
\bottomrule
\end{tabular}
\end{table}

\paragraph{Conversion of H$_2^+$ into H$_3^+$ and collisions with atoms} In the tables electrons destroy every H$_2^+$. H$_2^+$ + H $\to$ H$_2$ + H$^+$ ($k_\mathrm{H}=6.4\times10^{-10}$~\cms{}~\cite{Karpas1979}, measured at room temperature; its value at eV collision energies is not known) returns the proton, and H$_2^+$ + H$_2$ $\to$ H$_3^+$ + H ($k_3=2.1\times10^{-9}$~\cms, Langevin~\cite{GioumousisStevenson1958}) leads to H$_3^+$, whose DR (into H$_2$ + H or three atoms) removes the proton; at collision energies of eV, as for ions formed by CX, $k_3$ lies below the Langevin value. Per CX event,
\begin{equation}
k_\mathrm{MAR,CX}'\simeq a\,k_\mathrm{MAR,CX}\,(1-f_\mathrm{H}-f_3)+k_\mathrm{CX}\,f_3\,Y_3,
\label{eq:h3corr}
\end{equation}
\tightpar with $f_\mathrm{H}=k_\mathrm{H}n_\mathrm{H}/D$, $f_3=k_3n_{\mathrm{H}_2}/D$, $D=k_en_e+k_\mathrm{H}n_\mathrm{H}+k_3n_{\mathrm{H}_2}$, $k_e$ the electron destruction rate coefficient of the ion formed by CX of the level (record), $Y_3$ the fraction of H$_3^+$ destroyed by DR (1.00 at $T_e\le1.6$~eV to 0.14 at 10~eV~\cite{Janev2003}), and $a$ the ratio of $k_\mathrm{MAR,CX}$ with the relaxation and dissociation of H$_2^+$ by atoms added to eq.~(\ref{eq:qss}) to that without them ($a=1$ for $n_\mathrm{H}=0$). It agrees with the full ion balance within 7\% for the population averages at $n_{\mathrm{H}_2}/n_e=0.4$ and 1 and $n_e=10^{19}$--$10^{21}$~m$^{-3}$ and is an upper estimate (Langevin capture, every DR of H$_3^+$ counted as MAR); with $Y_3=0$, i.e.\ no MAR through H$_3^+$, it gives the lower estimate.

\tightpar We computed two examples of use, whose results the conclusions give: the conversion of the molecular Balmer-$\alpha$ emission into MAR, and a self-consistent flux tube, in which the plasma is solved together with the neutrals along the tube and the molecular data, the conditions of table~\ref{tab:conditions} and the isotope are replaced in turn.

\section{Conclusions}
\begin{enumerate}\setlength{\itemsep}{0pt}
\item \tightpar \textit{Tables.} The record gives fourteen channels classified by the final atoms, for H$_2$ in the levels $(v,J)$ and for its five isotopologues in the vibrational levels at $J=0$, with DR resolved in the principal quantum number $n$ of the excited fragment and with corrections, and for the table of H$_2$ in the rotational level $J=0$ coherent realizations of the estimated input uncertainty. No experiment has tested the tables directly. We recommend the central calculation and give the uncertainty as quantile factors (H$_2$, D$_2$, T$_2$) and realizations (H$_2$).
\item \tightpar \textit{Uncertainty.} The input uncertainty (16--84\%) of MAR relative to the tables is 0.63--2.4 for the vibrational levels $v\le4$ at electron temperatures of 2.5--6.3~eV and densities of $10^{19}$--$10^{20}$~m$^{-3}$, 0.63--1.8 at 1--1.6~eV and 0.49--3.1 at $10^{21}$~m$^{-3}$ (2.5--6.3~eV). At 2.5--6.3~eV the largest single input is the CX of the level at $10^{19}$~m$^{-3}$ and, for $v=1$--3, at $10^{20}$~m$^{-3}$; for $v=0$ and 4 at $10^{20}$~m$^{-3}$ and for all $v\le4$ at $10^{21}$~m$^{-3}$ it is the $n$ distribution of the DR fragments. With the CX known exactly the first range would still be 0.65--2.1. At relative temperatures of 1--1.7~eV the CX of $v=3$ may be larger than the upper end of its range (section~\ref{sec:cx}). Below the lowest computed collision energy the CX of $v\ge1$ is extrapolated; this part is at most 0.56 of it (median over the levels 0.15) at 0.63~eV and 0.34 (0.08) at 1~eV. In application the conditions of table~\ref{tab:conditions} (ion temperature, vibrational population, Lyman opacity and, at high density, conversion into H$_3^+$) can matter more.
\item \tightpar \textit{Density.} MAR falls with density because the excited DR fragments are ionized again, much as in the effective coefficients of AMJUEL; the tables resolve it in the vibrational level $v$ of the molecule and the principal quantum number $n$ of the excited fragment, conditional on the $n$ distribution of the companion paper, whose shape changes it by up to a factor of 2.0 at $10^{21}$~m$^{-3}$.
\item \tightpar \textit{Isotopes.} The present data do not determine the isotope ratio of MAR. Without an isotope dependence of DR and CX the D$_2$/H$_2$ ratio of the ground level is 0.82--0.98 at 0.63--1.6~eV; with both drawn in their estimated ranges its 2.5--97.5\% range is 0.29--1.28. For relative temperatures below about 1~eV the CX ratio may be smaller than the lower end of its estimated range, and the ratio of MAR would then be smaller still (section~\ref{sec:iso}). If the true CX ratio is that of the tables, showing that the D$_2$/H$_2$ ratio is below 1 (2.5--97.5\%) at 0.63--1.6~eV needs the isotope ratios of CX and DR both to 10--17\%, or that of DR to 36--62\% if CX were known exactly; the CX ratio alone does not suffice with the present range of DR. At 2.5--10~eV it needs both to 12--21\%, or that of DR to 18--33\% with CX exact. If CX has no isotope dependence it needs both to 1--8\% at 0.63--1.6~eV and may not be possible.
\item \tightpar \textit{Measurements.} The following would help most: level-resolved CX of vibrationally excited H$_2$ and D$_2$ below 2~eV, for which none exists (the CX of the level carries 0.38--0.60 of the variance of $\ln$~MAR for $v=1$--3 and 0.19--0.32 for $v=4$ at 2.5--6.3~eV and $10^{19}$--$10^{20}$~m$^{-3}$, section~\ref{sec:uncert}); the DR and its fragment distribution for vibrationally excited H$_2^+$ and D$_2^+$, which matter more with increasing density; the isotope ratio of the CX of $v=0$ near threshold; H$_2^+$ densities and the populations of the high vibrational levels in a recombining plasma of known ion temperature.
\item \tightpar \textit{Examples of use.} The data enter to first order where MAR is inferred from emission: the conversion of molecular H$\alpha$ into MAR changes by factors of 0.91--1.69 among the alternatives of the molecular data (0.63--3.2~eV, $10^{19}$--$10^{20}$~m$^{-3}$). In a closed flux tube at fixed power and upstream density the molecular data sets compared here change the target ion flux by at most 8\% and its largest value by at most 7\%, so that this flux does not discriminate between them. Beyond the rollover the vibrational population matters more than the choice of the data set, through the energy that the molecules take from the plasma and through electron--ion recombination: with all molecules in $v=0$ the flux at the highest upstream density is 13\% smaller although MAR is smaller too.
\end{enumerate}

\section*{Explanation of Tables}\addcontentsline{toc}{section}{Explanation of Tables}\label{sec:expl}
\paragraph{Table~\ref{tab:channels}. Channels of the tables} \tightpar Each channel is a complete path from the initial level $(v,J)$ of the molecule to the final atoms, numbered and named as in the record. Columns: number and name of the channel; ``$\times$'', the density by which the rate coefficient (per molecule in the initial level) is multiplied; $\Delta N_{\mathrm{H}^+}$, the net number of protons produced per molecule destroyed, counted after the excited atoms are followed; the path; and the category (dissociation, MAD, MAI or MAR).

\paragraph{Tables of the record} \tightpar The record holds the channel rate coefficients of table~\ref{tab:channels} on the grids of section~\ref{sec:temp} (the $J=0$ tables of the six isotopologues and the $(v,J)$ table of H$_2$), the alternative and variant tables, the tables for the corrections of section~\ref{sec:use}, the 16 and 84\% factors of the input uncertainty and its coherent realizations. The rate coefficients are in cm$^3$\,s$^{-1}$ (MAR of $v=7$ at 2.5~eV and $10^{19}$~m$^{-3}$: $2.2\times10^{-9}$~cm$^3$\,s$^{-1}$ $=2.2\times10^{-15}$~m$^3$\,s$^{-1}$; the population averages are in m$^3$\,s$^{-1}$). Interpolate $\ln k$ linearly in $1/T_e$ and $\ln n_e$ (MAR within 3\% at 0.25--100~eV). Use the table of each isotopologue: the level number does not carry over, and at 1.6~eV and $10^{20}$~m$^{-3}$ MAR of H$_2(v=4)$ is 30 times that of D$_2(v=4)$, whose CX is still endothermic. The CX channels of the main tables are at $T_\mathrm{rel}=2T_e/3$, not at the ion temperature that H2VIBR takes as argument; evaluate them at the actual relative temperature and flow with the $T_\mathrm{rel}$ tables, use the $(v,J)$ tables for rotationally hot molecules ($T_\mathrm{rot}\gtrsim1000$~K; their CX may be too small at low $v$ and high $J$, section~\ref{sec:temp}) and apply the other corrections of table~\ref{tab:conditions} where its conditions fail. The tables give the destruction of a molecule in a given level; transitions between the levels of the neutral molecule are not contained in them. A code that follows these levels must take the vibrational and rotational transitions by electron and proton impact, and the excitation of the electronic states followed by radiative decay to other levels, from other data; those used in our zero-dimensional model are named in section~\ref{sec:example}. Codes that do not follow the vibrational population should use the population-averaged MAR of the record rather than $v=0$ alone; codes that follow H$_2^+$ or H$^-$ use the entrance and ion destruction rates of the record instead of channels 2--12, which contain the whole fate of these ions. Codes with the AMJUEL format of polynomial fits find them in the record. For the input uncertainty use the 16 and 84\% factors point by point, or the 200 coherent realizations for population averages and transport runs (for D$_2$ and T$_2$ the isotope factors), and give the effect of the conditions of table~\ref{tab:conditions} separately. The documentation of the record describes the files and their units.

\paragraph{Tables~\ref{tab:repv}--\ref{tab:repiso}. Representative values} \tightpar Values of the recommended tables at temperatures of their grid (0.63 to 10~eV: every second point), for orientation and for checking an implementation: MAR and total destruction against $v$ at $10^{19}$ and $10^{20}$~m$^{-3}$ (tables~\ref{tab:repv} and~\ref{tab:repv20}), all channels for three levels (table~\ref{tab:repch}) and MAR of the ground level of the six isotopologues at two densities (table~\ref{tab:repiso}). $a(-b)$ stands for $a\times10^{-b}$. The conditions are those of the tables ($J=0$, $n_{\mathrm{H}^+}=n_e$, $T_\mathrm{rel}=2T_e/3$, optically thin); the range of validity, smaller than the grid and different for each molecule, is given in section~\ref{sec:temp}, and the uncertainty in section~\ref{sec:uncert}.

\begin{table}
\caption{MAR (through CX and DR and through DA and MN, channels 5 and 6 of table~\ref{tab:channels}) and total destruction (sum of all channels, $n_{\mathrm{H}^+}=n_e$) of H$_2$ in the vibrational levels $v$ (rotational level $J=0$) in cm$^3$\,s$^{-1}$ at $n_e=10^{19}$~m$^{-3}$.}\label{tab:repv}
\centering\scriptsize
\setlength{\tabcolsep}{4pt}\begin{tabular}{@{}rccccccc@{}}
\toprule
 & \multicolumn{7}{c}{$T_e$ (eV)}\\
$v$ & 0.63 & 1.0 & 1.6 & 2.5 & 4.0 & 6.3 & 10\\
\midrule
\multicolumn{8}{@{}l}{MAR}\\
0 & 2.10($-12$) & 7.66($-12$) & 1.39($-11$) & 1.63($-11$) & 1.44($-11$) & 1.12($-11$) & 8.72($-12$)\\
1 & 9.60($-12$) & 2.01($-11$) & 2.46($-11$) & 2.43($-11$) & 2.57($-11$) & 2.90($-11$) & 3.03($-11$)\\
2 & 2.59($-11$) & 4.42($-11$) & 4.78($-11$) & 4.74($-11$) & 5.57($-11$) & 6.68($-11$) & 7.04($-11$)\\
3 & 1.48($-10$) & 1.51($-10$) & 1.23($-10$) & 1.10($-10$) & 1.31($-10$) & 1.58($-10$) & 1.64($-10$)\\
4 & 2.57($-9$) & 2.22($-9$) & 1.56($-9$) & 1.03($-9$) & 7.33($-10$) & 5.55($-10$) & 4.14($-10$)\\
5 & 2.46($-9$) & 2.65($-9$) & 2.14($-9$) & 1.53($-9$) & 1.08($-9$) & 7.45($-10$) & 5.06($-10$)\\
6 & 4.10($-9$) & 3.73($-9$) & 2.51($-9$) & 1.54($-9$) & 9.92($-10$) & 6.81($-10$) & 4.83($-10$)\\
7 & 8.02($-9$) & 6.72($-9$) & 4.05($-9$) & 2.16($-9$) & 1.21($-9$) & 7.33($-10$) & 4.71($-10$)\\
8 & 1.22($-8$) & 8.68($-9$) & 4.47($-9$) & 2.05($-9$) & 1.03($-9$) & 5.86($-10$) & 3.67($-10$)\\
9 & 1.45($-8$) & 9.36($-9$) & 4.42($-9$) & 1.81($-9$) & 8.11($-10$) & 4.26($-10$) & 2.55($-10$)\\
10 & 1.17($-8$) & 7.35($-9$) & 3.29($-9$) & 1.24($-9$) & 5.07($-10$) & 2.52($-10$) & 1.51($-10$)\\
11 & 8.72($-9$) & 5.48($-9$) & 2.41($-9$) & 8.58($-10$) & 3.25($-10$) & 1.54($-10$) & 9.26($-11$)\\
12 & 6.58($-9$) & 4.13($-9$) & 1.79($-9$) & 6.19($-10$) & 2.22($-10$) & 1.01($-10$) & 6.16($-11$)\\
13 & 4.34($-9$) & 2.74($-9$) & 1.19($-9$) & 4.07($-10$) & 1.44($-10$) & 6.50($-11$) & 4.12($-11$)\\
14 & 1.97($-9$) & 1.25($-9$) & 5.48($-10$) & 1.94($-10$) & 7.37($-11$) & 3.71($-11$) & 2.57($-11$)\\
\midrule
\multicolumn{8}{@{}l}{total destruction}\\
0 & 2.77($-12$) & 1.70($-11$) & 1.05($-10$) & 6.40($-10$) & 2.51($-9$) & 6.50($-9$) & 1.28($-8$)\\
1 & 1.27($-11$) & 5.07($-11$) & 2.51($-10$) & 1.14($-9$) & 3.59($-9$) & 8.24($-9$) & 1.52($-8$)\\
2 & 3.47($-11$) & 1.18($-10$) & 4.82($-10$) & 1.76($-9$) & 4.78($-9$) & 1.01($-8$) & 1.81($-8$)\\
3 & 1.93($-10$) & 3.51($-10$) & 9.07($-10$) & 2.59($-9$) & 6.23($-9$) & 1.24($-8$) & 2.16($-8$)\\
4 & 3.32($-9$) & 4.28($-9$) & 5.67($-9$) & 8.20($-9$) & 1.26($-8$) & 1.93($-8$) & 2.88($-8$)\\
5 & 3.15($-9$) & 5.07($-9$) & 7.70($-9$) & 1.15($-8$) & 1.66($-8$) & 2.35($-8$) & 3.27($-8$)\\
6 & 5.09($-9$) & 6.81($-9$) & 9.10($-9$) & 1.26($-8$) & 1.75($-8$) & 2.45($-8$) & 3.46($-8$)\\
7 & 9.66($-9$) & 1.17($-8$) & 1.39($-8$) & 1.69($-8$) & 2.11($-8$) & 2.73($-8$) & 3.66($-8$)\\
8 & 1.48($-8$) & 1.55($-8$) & 1.68($-8$) & 1.91($-8$) & 2.27($-8$) & 2.84($-8$) & 3.73($-8$)\\
9 & 1.90($-8$) & 1.95($-8$) & 2.06($-8$) & 2.24($-8$) & 2.52($-8$) & 3.00($-8$) & 3.83($-8$)\\
10 & 1.98($-8$) & 2.18($-8$) & 2.37($-8$) & 2.52($-8$) & 2.72($-8$) & 3.12($-8$) & 3.89($-8$)\\
11 & 2.08($-8$) & 2.45($-8$) & 2.70($-8$) & 2.82($-8$) & 2.92($-8$) & 3.22($-8$) & 3.91($-8$)\\
12 & 2.52($-8$) & 2.89($-8$) & 3.08($-8$) & 3.11($-8$) & 3.12($-8$) & 3.35($-8$) & 3.98($-8$)\\
13 & 3.24($-8$) & 3.54($-8$) & 3.61($-8$) & 3.50($-8$) & 3.39($-8$) & 3.53($-8$) & 4.11($-8$)\\
14 & 4.01($-8$) & 4.28($-8$) & 4.29($-8$) & 4.11($-8$) & 3.94($-8$) & 4.01($-8$) & 4.53($-8$)\\
\bottomrule
\end{tabular}
\end{table}

\begin{table}
\caption{As table~\ref{tab:repv}, at $n_e=10^{20}$~m$^{-3}$: MAR (through CX and DR and through DA and MN, channels 5 and 6) and total destruction (sum of all channels, $n_{\mathrm{H}^+}=n_e$) of H$_2$ in the vibrational levels $v$ ($J=0$) in cm$^3$\,s$^{-1}$.}\label{tab:repv20}
\centering\scriptsize
\setlength{\tabcolsep}{4pt}\begin{tabular}{@{}rccccccc@{}}
\toprule
 & \multicolumn{7}{c}{$T_e$ (eV)}\\
$v$ & 0.63 & 1.0 & 1.6 & 2.5 & 4.0 & 6.3 & 10\\
\midrule
\multicolumn{8}{@{}l}{MAR}\\
0 & 1.70($-12$) & 5.09($-12$) & 7.52($-12$) & 7.36($-12$) & 5.83($-12$) & 4.38($-12$) & 3.44($-12$)\\
1 & 7.77($-12$) & 1.36($-11$) & 1.36($-11$) & 1.13($-11$) & 1.07($-11$) & 1.17($-11$) & 1.22($-11$)\\
2 & 2.08($-11$) & 2.93($-11$) & 2.60($-11$) & 2.18($-11$) & 2.32($-11$) & 2.69($-11$) & 2.82($-11$)\\
3 & 1.19($-10$) & 1.01($-10$) & 6.75($-11$) & 5.12($-11$) & 5.52($-11$) & 6.41($-11$) & 6.61($-11$)\\
4 & 2.09($-9$) & 1.52($-9$) & 8.99($-10$) & 5.08($-10$) & 3.25($-10$) & 2.34($-10$) & 1.70($-10$)\\
5 & 1.92($-9$) & 1.72($-9$) & 1.17($-9$) & 7.29($-10$) & 4.62($-10$) & 3.04($-10$) & 2.02($-10$)\\
6 & 3.01($-9$) & 2.24($-9$) & 1.27($-9$) & 6.76($-10$) & 3.96($-10$) & 2.59($-10$) & 1.81($-10$)\\
7 & 5.68($-9$) & 3.89($-9$) & 1.96($-9$) & 9.08($-10$) & 4.63($-10$) & 2.67($-10$) & 1.70($-10$)\\
8 & 8.57($-9$) & 4.96($-9$) & 2.13($-9$) & 8.50($-10$) & 3.89($-10$) & 2.13($-10$) & 1.33($-10$)\\
9 & 1.01($-8$) & 5.31($-9$) & 2.09($-9$) & 7.51($-10$) & 3.10($-10$) & 1.58($-10$) & 9.50($-11$)\\
10 & 8.15($-9$) & 4.17($-9$) & 1.57($-9$) & 5.22($-10$) & 2.00($-10$) & 9.79($-11$) & 5.93($-11$)\\
11 & 6.06($-9$) & 3.12($-9$) & 1.16($-9$) & 3.68($-10$) & 1.33($-10$) & 6.27($-11$) & 3.83($-11$)\\
12 & 4.58($-9$) & 2.36($-9$) & 8.64($-10$) & 2.68($-10$) & 9.25($-11$) & 4.24($-11$) & 2.62($-11$)\\
13 & 3.03($-9$) & 1.56($-9$) & 5.74($-10$) & 1.77($-10$) & 6.01($-11$) & 2.75($-11$) & 1.76($-11$)\\
14 & 1.37($-9$) & 7.11($-10$) & 2.64($-10$) & 8.37($-11$) & 3.04($-11$) & 1.52($-11$) & 1.05($-11$)\\
\midrule
\multicolumn{8}{@{}l}{total destruction}\\
0 & 2.77($-12$) & 1.70($-11$) & 1.05($-10$) & 6.40($-10$) & 2.51($-9$) & 6.50($-9$) & 1.28($-8$)\\
1 & 1.27($-11$) & 5.07($-11$) & 2.51($-10$) & 1.14($-9$) & 3.59($-9$) & 8.24($-9$) & 1.52($-8$)\\
2 & 3.47($-11$) & 1.18($-10$) & 4.82($-10$) & 1.76($-9$) & 4.78($-9$) & 1.01($-8$) & 1.81($-8$)\\
3 & 1.93($-10$) & 3.51($-10$) & 9.07($-10$) & 2.59($-9$) & 6.23($-9$) & 1.24($-8$) & 2.16($-8$)\\
4 & 3.32($-9$) & 4.28($-9$) & 5.67($-9$) & 8.20($-9$) & 1.26($-8$) & 1.93($-8$) & 2.88($-8$)\\
5 & 3.15($-9$) & 5.07($-9$) & 7.70($-9$) & 1.15($-8$) & 1.66($-8$) & 2.35($-8$) & 3.27($-8$)\\
6 & 5.09($-9$) & 6.81($-9$) & 9.10($-9$) & 1.26($-8$) & 1.75($-8$) & 2.45($-8$) & 3.46($-8$)\\
7 & 9.66($-9$) & 1.17($-8$) & 1.39($-8$) & 1.69($-8$) & 2.11($-8$) & 2.73($-8$) & 3.66($-8$)\\
8 & 1.48($-8$) & 1.55($-8$) & 1.68($-8$) & 1.91($-8$) & 2.27($-8$) & 2.84($-8$) & 3.73($-8$)\\
9 & 1.90($-8$) & 1.95($-8$) & 2.06($-8$) & 2.24($-8$) & 2.52($-8$) & 3.00($-8$) & 3.83($-8$)\\
10 & 1.98($-8$) & 2.18($-8$) & 2.37($-8$) & 2.52($-8$) & 2.72($-8$) & 3.12($-8$) & 3.89($-8$)\\
11 & 2.08($-8$) & 2.45($-8$) & 2.70($-8$) & 2.82($-8$) & 2.92($-8$) & 3.22($-8$) & 3.91($-8$)\\
12 & 2.52($-8$) & 2.89($-8$) & 3.08($-8$) & 3.11($-8$) & 3.12($-8$) & 3.35($-8$) & 3.98($-8$)\\
13 & 3.24($-8$) & 3.54($-8$) & 3.61($-8$) & 3.50($-8$) & 3.39($-8$) & 3.53($-8$) & 4.11($-8$)\\
14 & 4.01($-8$) & 4.28($-8$) & 4.29($-8$) & 4.11($-8$) & 3.94($-8$) & 4.01($-8$) & 4.53($-8$)\\
\bottomrule
\end{tabular}
\end{table}

\begin{table}
\caption{Rate coefficients of the fourteen channels (table~\ref{tab:channels}) of H$_2$ in the vibrational levels $v$ ($J=0$) in cm$^3$\,s$^{-1}$ at $n_e=10^{19}$~m$^{-3}$ and $T_e=1$, 2.5 and 6.3~eV.}\label{tab:repch}
\centering\scriptsize
\setlength{\tabcolsep}{2.3pt}\begin{tabular}{@{}rlccccccccc@{}}
\toprule
 & & \multicolumn{3}{c}{$v=0$} & \multicolumn{3}{c}{$v=4$} & \multicolumn{3}{c}{$v=8$}\\
 & channel & 1.0 & 2.5 & 6.3 & 1.0 & 2.5 & 6.3 & 1.0 & 2.5 & 6.3\\
\midrule
0 & DS ground & 2.35($-16$) & 5.11($-12$) & 2.96($-10$) & 5.16($-15$) & 2.40($-11$) & 8.77($-10$) & 2.92($-14$) & 5.07($-11$) & 1.26($-9$)\\
1 & DS ion & 1.20($-17$) & 3.51($-13$) & 2.25($-11$) & 2.63($-16$) & 1.65($-12$) & 6.69($-11$) & 1.49($-15$) & 3.49($-12$) & 9.62($-11$)\\
2 & ION DR ion & 2.73($-16$) & 4.24($-12$) & 1.23($-10$) & 9.22($-16$) & 5.39($-12$) & 1.18($-10$) & 2.76($-15$) & 9.03($-12$) & 1.54($-10$)\\
3 & ION DR ground & 1.01($-15$) & 6.02($-12$) & 1.24($-10$) & 3.49($-15$) & 7.99($-12$) & 1.23($-10$) & 9.08($-15$) & 1.19($-11$) & 1.44($-10$)\\
4 & CX DR ion & 1.83($-12$) & 1.15($-11$) & 1.11($-11$) & 4.44($-10$) & 6.00($-10$) & 4.93($-10$) & 6.98($-10$) & 9.17($-10$) & 5.56($-10$)\\
5 & CX DR ground & 7.65($-12$) & 1.63($-11$) & 1.12($-11$) & 2.08($-9$) & 9.87($-10$) & 5.48($-10$) & 2.04($-9$) & 1.09($-9$) & 4.75($-10$)\\
6 & DA MN ground & 7.78($-15$) & 1.41($-14$) & 2.07($-14$) & 1.38($-10$) & 4.22($-11$) & 7.02($-12$) & 6.64($-9$) & 9.57($-10$) & 1.11($-10$)\\
7 & DA MN ion & 6.58($-16$) & 2.67($-15$) & 4.94($-15$) & 1.17($-11$) & 7.93($-12$) & 1.63($-12$) & 5.61($-10$) & 1.80($-10$) & 2.57($-11$)\\
8 & ION H2pDE & 7.83($-16$) & 2.35($-11$) & 1.78($-9$) & 2.97($-15$) & 3.79($-11$) & 2.32($-9$) & 9.04($-15$) & 5.81($-11$) & 2.91($-9$)\\
9 & CX H2pDE & 5.58($-12$) & 6.93($-11$) & 1.77($-10$) & 1.42($-9$) & 3.73($-9$) & 7.08($-9$) & 1.54($-9$) & 4.72($-9$) & 8.82($-9$)\\
10 & DA detach & 1.96($-15$) & 4.13($-14$) & 2.11($-13$) & 3.49($-11$) & 1.24($-10$) & 7.14($-11$) & 1.68($-9$) & 2.81($-9$) & 1.13($-9$)\\
11 & ION H2pDI & 4.48($-24$) & 9.57($-16$) & 3.54($-12$) & 1.67($-23$) & 1.45($-15$) & 3.90($-12$) & 3.57($-23$) & 1.44($-15$) & 3.57($-12$)\\
12 & CX H2pDI & 3.99($-20$) & 2.79($-15$) & 3.64($-13$) & 1.28($-17$) & 2.66($-13$) & 2.09($-11$) & 6.43($-18$) & 1.02($-13$) & 1.04($-11$)\\
13 & DS triplet & 1.89($-12$) & 5.03($-10$) & 3.95($-9$) & 1.56($-10$) & 2.63($-9$) & 7.57($-9$) & 2.36($-9$) & 8.32($-9$) & 1.27($-8$)\\
\bottomrule
\end{tabular}
\end{table}

\begin{table}
\caption{MAR of the ground level ($v=0$, $J=0$) of the six isotopologues in cm$^3$\,s$^{-1}$ (HD and HT with H$^+$, D$_2$ and DT with D$^+$, T$_2$ with T$^+$; isotope-independent DR), all at the relative temperature $T_\mathrm{rel}=2T_e/3$, which is $T_i=T_e$ with cold molecules for H$_2$, D$_2$ and T$_2$ only (section~\ref{sec:temp}). The uncertainty of the ratios to H$_2$ is in table~\ref{tab:iso}; HD, HT and DT are indicative below 1~eV, where their order among themselves is not determined.}\label{tab:repiso}
\centering\scriptsize
\setlength{\tabcolsep}{4pt}\begin{tabular}{@{}llccccccc@{}}
\toprule
 & & \multicolumn{7}{c}{$T_e$ (eV)}\\
 & $n_e$ (m$^{-3}$) & 0.63 & 1.0 & 1.6 & 2.5 & 4.0 & 6.3 & 10\\
\midrule
H$_2$ & $10^{19}$ & 2.10($-12$) & 7.66($-12$) & 1.39($-11$) & 1.63($-11$) & 1.44($-11$) & 1.12($-11$) & 8.72($-12$)\\
 & $10^{20}$ & 1.70($-12$) & 5.09($-12$) & 7.52($-12$) & 7.36($-12$) & 5.83($-12$) & 4.38($-12$) & 3.44($-12$)\\
HD & $10^{19}$ & 2.02($-12$) & 7.24($-12$) & 1.30($-11$) & 1.50($-11$) & 1.33($-11$) & 1.03($-11$) & 8.04($-12$)\\
 & $10^{20}$ & 1.61($-12$) & 4.73($-12$) & 6.81($-12$) & 6.58($-12$) & 5.20($-12$) & 3.91($-12$) & 3.08($-12$)\\
D$_2$ & $10^{19}$ & 1.73($-12$) & 5.99($-12$) & 1.04($-11$) & 1.20($-11$) & 1.06($-11$) & 8.26($-12$) & 6.47($-12$)\\
 & $10^{20}$ & 1.35($-12$) & 3.74($-12$) & 5.16($-12$) & 4.92($-12$) & 3.91($-12$) & 2.97($-12$) & 2.36($-12$)\\
HT & $10^{19}$ & 1.98($-12$) & 7.04($-12$) & 1.25($-11$) & 1.45($-11$) & 1.28($-11$) & 9.92($-12$) & 7.75($-12$)\\
 & $10^{20}$ & 1.57($-12$) & 4.54($-12$) & 6.49($-12$) & 6.24($-12$) & 4.93($-12$) & 3.71($-12$) & 2.92($-12$)\\
DT & $10^{19}$ & 1.68($-12$) & 5.77($-12$) & 1.00($-11$) & 1.14($-11$) & 1.01($-11$) & 7.84($-12$) & 6.14($-12$)\\
 & $10^{20}$ & 1.30($-12$) & 3.56($-12$) & 4.86($-12$) & 4.61($-12$) & 3.66($-12$) & 2.78($-12$) & 2.21($-12$)\\
T$_2$ & $10^{19}$ & 1.56($-12$) & 5.29($-12$) & 9.02($-12$) & 1.02($-11$) & 8.89($-12$) & 6.89($-12$) & 5.37($-12$)\\
 & $10^{20}$ & 1.20($-12$) & 3.23($-12$) & 4.31($-12$) & 4.04($-12$) & 3.19($-12$) & 2.42($-12$) & 1.91($-12$)\\
\bottomrule
\end{tabular}
\end{table}

\section*{Acknowledgements}
{\sloppy This work was supported by the JST Moonshot R\&D Program, Japan, Grant Number JPMJMS24A3, and by the NIFS Collaborative Research Program (NIFS25KSPT009, NIFS24KIPT013 and NIFS22KIGS002). We acknowledge the use of the OPEN-ADAS database, of the MCCC database of molecular collision data, of the IAEA CollisionDB and of the LXCat platform.\par}

\section*{Declaration of generative AI and AI-assisted technologies}
During the preparation of this work the author used Claude Code (Anthropic) to assist with code development, data analysis (including the digitization of published figures), checks of the literature and of the numerical values, internal review of the drafts, and the structuring and English-language editing of the manuscript. The author reviewed and edited all code, results and text as needed and takes full responsibility for the content of the article.

\section*{Declaration of competing interest}
The author declares no conflict of interest.

\section*{Data availability}
\begin{itemize}\setlength{\itemsep}{0pt}
\item \tightpar \textit{Tables and code.} The tables, the numerical data of all figures and the code (MIT licence) with which they and the numbers of this paper were computed are deposited at Zenodo~\cite{ZenodoPaper2} (\url{https://doi.org/10.5281/zenodo.23615241}). The record will be made public on acceptance of this article. So that the main tables can be used before then, their values are given as plain text files that can be downloaded from the arXiv page of this article (ancillary files): for $J=0$, all $v$ of the six molecules, $T_e=0.3$--14.7~eV and $n_e=10^{16}$--$10^{21}$~m$^{-3}$ they give MAR through CX and through DA, MAD, MAI, the dissociation without an intermediate ion and the total destruction, with the 16 and 84\% factors of MAR for H$_2$, D$_2$ and T$_2$. A program in the record recomputes the numbers of this paper; the documentation of the record names those that need other inputs.
\item \tightpar \textit{Companion data.} The molecular-ion data are those of the data set of the companion paper~\cite{ZenodoPaper1}, to be made public together with this record. The main tables cannot be computed from this record alone: the code needs the six files of rate coefficients of the companion data set and the third-party data below; the documentation of the record lists them. Revised companion data lead to a new version of the record. The self-consistent flux tube and the comparisons with AMJUEL need, besides the record, third-party inputs (the atomic data and the AMJUEL and H2VIBR coefficients) that the documentation lists.
\item \tightpar \textit{Third-party data.} Third-party values and values derived from them are listed in the licence notes of the record and excluded from its CC BY and MIT grants. The MCCC cross sections, the R-matrix effective collision strengths as distributed by OPEN-ADAS and table~1 of Phelps~\cite{Phelps1990} are not redistributed; the documentation of the code lists them and where to obtain them. The CX cross sections of Krsti\'c (IAEA CollisionDB, CC BY 4.0) are included as a merged table; Eq.~(\ref{eq:sum}) can be checked with the record alone.
\end{itemize}

\setlength{\bibsep}{0pt}\renewcommand{\bibfont}{\footnotesize}
\bibliographystyle{elsarticle-num}
\bibliography{refs}

\end{document}